\documentclass[
  reprint,
  aps,
  prl,
  superscriptaddress,
  amsmath,
  amssymb,
  floatfix
]{revtex4-2}

\usepackage[T1]{fontenc}
\usepackage[utf8]{inputenc}
\usepackage{graphicx}
\usepackage{bm}
\usepackage{mathrsfs}
\usepackage{multirow}
\usepackage{booktabs}
\usepackage{xcolor}
\usepackage{textcomp}
\usepackage[percent]{overpic}
\usepackage[hidelinks]{hyperref}
\usepackage{capt-of}
\usepackage{threeparttable}

\providecommand{\aap}{Astron. Astrophys.}

\providecommand{\aj}{Astron. J.}
\providecommand{\apj}{Astrophys. J.}
\providecommand{\apjl}{Astrophys. J. Lett.}
\providecommand{\apjs}{Astrophys. J. Suppl. Ser.}
\providecommand{\mnras}{Mon. Not. R. Astron. Soc.}
\providecommand{\araa}{Annu. Rev. Astron. Astrophys.}
\providecommand{\nat}{Nature}

\providecommand{\prl}{Phys. Rev. Lett.}
\providecommand{\pasp}{Publ. Astron. Soc. Pac.}

\newcommand{\equalcontributionnote}{These authors contributed equally to this work.}
\newcommand{\correspondingauthorsnote}{Corresponding authors: Xiang-Yu Wang (xywang@nju.edu.cn) and Eleonora Troja (eleonora.troja@uniroma2.it).}

\begin{document}

\title{A fast X-ray transient consistent with the cocoon emission from a neutron star merger}

\author{Cui-Yuan Dai}
\thanks{\equalcontributionnote}
\affiliation{School of Astronomy and Space Science, Nanjing University, Nanjing 210023, China}
\affiliation{Key Laboratory of Modern Astronomy and Astrophysics (Nanjing University), Ministry of Education, Nanjing 210023, China}

\author{Yu-Han Yang}
\thanks{\equalcontributionnote}
\affiliation{Department of Physics, University of Rome ``Tor Vergata'', Via della Ricerca Scientifica 1, Rome I-00133, Italy}

\author{Xiang-Yu Wang}
\thanks{\correspondingauthorsnote}
\affiliation{School of Astronomy and Space Science, Nanjing University, Nanjing 210023, China}
\affiliation{Key Laboratory of Modern Astronomy and Astrophysics (Nanjing University), Ministry of Education, Nanjing 210023, China}

\author{Eleonora Troja}
\thanks{\correspondingauthorsnote}
\affiliation{Department of Physics, University of Rome ``Tor Vergata'', Via della Ricerca Scientifica 1, Rome I-00133, Italy}

\author{Yi-Yun Huang}
\affiliation{School of Astronomy and Space Science, Nanjing University, Nanjing 210023, China}
\affiliation{Key Laboratory of Modern Astronomy and Astrophysics (Nanjing University), Ministry of Education, Nanjing 210023, China}

\author{Jian-He Zheng}
\affiliation{School of Astronomy and Space Science, Nanjing University, Nanjing 210023, China}
\affiliation{Key Laboratory of Modern Astronomy and Astrophysics (Nanjing University), Ministry of Education, Nanjing 210023, China}

\author{Bing Zhang}
\affiliation{The Hong Kong Institute for Astronomy and Astrophysics, The University of Hong Kong, Pokfulam Road, Hong Kong, China}
\affiliation{Department of Physics, The University of Hong Kong, Pokfulam Road, Hong Kong, China}

\author{Hua-Li Li}
\affiliation{National Astronomical Observatories, Chinese Academy of Sciences, Beijing 100101, China}

\author{Dong Xu}
\affiliation{National Astronomical Observatories, Chinese Academy of Sciences, Beijing 100101, China}

\author{Li-Ping Xin}
\affiliation{National Astronomical Observatories, Chinese Academy of Sciences, Beijing 100101, China}
\affiliation{School of Astronomy and Space Science, University of Chinese Academy of Sciences, Beijing 101408, China}

\author{Zi-Pei Zhu}
\affiliation{National Astronomical Observatories, Chinese Academy of Sciences, Beijing 100101, China}

\author{Ailing Wang}
\affiliation{Yunnan Observatories, Chinese Academy of Sciences, Kunming 650216, China}
\affiliation{State Key Laboratory of Radio Astronomy and Technology, National Astronomical Observatories, Chinese Academy of Sciences, Beijing 100101, China}

\author{Tao An}
\affiliation{Department of Astronomy, School of Physical Sciences, University of Science and Technology of China, Hefei 230026, China}

\author{Zhi-Ping Jin}
\affiliation{Purple Mountain Observatory, Chinese Academy of Sciences, Nanjing 210023, China}
\affiliation{School of Astronomy and Space Sciences, University of Science and Technology of China, Hefei 230026, China}

\author{Qinyu Wu}
\affiliation{National Astronomical Observatories, Chinese Academy of Sciences, Beijing 100101, China}
\affiliation{School of Astronomy and Space Science, University of Chinese Academy of Sciences, Beijing 100049, China}

\author{Ignacio P\'erez-Garc\'ia}
\affiliation{Instituto de Astrof\'isica de Andaluc\'ia (IAA-CSIC), Glorieta de la Astronom\'ia s/n, 18008 Granada, Spain}
\affiliation{Departamento de Ingenier\'ia de Sistemas y Autom\'atica, Unidad Asociada al CSIC por el IAA, Escuela de Ingenier\'ias Industriales, Universidad de M\'alaga, C. Dr. Ortiz Ramos s/n, 29071 M\'alaga, Spain}

\author{Siyu Wu}
\affiliation{Purple Mountain Observatory, Chinese Academy of Sciences, Nanjing 210023, China}

\author{Alberto J. Castro-Tirado}
\affiliation{Instituto de Astrof\'isica de Andaluc\'ia (IAA-CSIC), Glorieta de la Astronom\'ia s/n, 18008 Granada, Spain}
\affiliation{Departamento de Ingenier\'ia de Sistemas y Autom\'atica, Unidad Asociada al CSIC por el IAA, Escuela de Ingenier\'ias Industriales, Universidad de M\'alaga, C. Dr. Ortiz Ramos s/n, 29071 M\'alaga, Spain}

\author{Maria Gritsevich}
\affiliation{Instituto de Astrof\'isica de Andaluc\'ia (IAA-CSIC), Glorieta de la Astronom\'ia s/n, 18008 Granada, Spain}

\author{Ruo-Yu Liu}
\affiliation{School of Astronomy and Space Science, Nanjing University, Nanjing 210023, China}
\affiliation{Key Laboratory of Modern Astronomy and Astrophysics (Nanjing University), Ministry of Education, Nanjing 210023, China}

\author{Yuan Liu}
\affiliation{National Astronomical Observatories, Chinese Academy of Sciences, Beijing 100101, China}

\author{Zi-Gao Dai}
\affiliation{Department of Astronomy, School of Physical Sciences, University of Science and Technology of China, Hefei 230026, China}

\author{Xue-Feng Wu}
\affiliation{Purple Mountain Observatory, Chinese Academy of Sciences, Nanjing 210023, China}
\affiliation{School of Astronomy and Space Sciences, University of Science and Technology of China, Hefei 230026, China}

\author{Weimin Yuan}
\affiliation{National Astronomical Observatories, Chinese Academy of Sciences, Beijing 100101, China}
\affiliation{School of Astronomy and Space Science, University of Chinese Academy of Sciences, Beijing 100049, China}

\author{Qiu-Ju Huang}
\affiliation{Purple Mountain Observatory, Chinese Academy of Sciences, Nanjing 210023, China}
\affiliation{School of Astronomy and Space Sciences, University of Science and Technology of China, Hefei 230026, China}

\author{Hai-Wu Pan}
\affiliation{National Astronomical Observatories, Chinese Academy of Sciences, Beijing 100101, China}

\author{Wenfeng Wen}
\affiliation{Shenzhen Key Laboratory of Ultraintense Laser and Advanced Material Technology, Center for Intense Laser Application Technology, and College of Engineering Physics, Shenzhen Technology University, Shenzhen 518118, China}

\author{Jiahua Wu}
\affiliation{Department of Astronomy, Guangzhou University, Guangzhou 510006, China}

\begin{abstract}
Neutron star mergers are established gravitational-wave sources and progenitors of short duration gamma-ray bursts (GRBs). As the GRB jet propagates through the merger ejecta, it deposits energy into the surrounding material, inflating a hot cocoon. Unlike the narrowly collimated jet, cocoon cooling emission is visible over a much wider range of viewing angles, offering a promising early electromagnetic counterpart to gravitational-wave events, especially for off-axis observers. Here we report the detection of an unusually short  ($\sim20$-second) soft X-ray transient by {\em Einstein Probe} (\textit{EP}), EP251021b, accompanying a weak, untriggered GRB.  The transient is well outside the stellar body of the putative host galaxy  at $z\simeq0.196$, while no underlying galaxy is detected in deep imaging at the transient position. The large  offset between the X-ray transient and  the host galaxy supports a neutron star merger origin for the transient. The unusually short duration of the X-ray emission and the low energetics in the gamma-ray emission (an isotropic-equivalent energy of $E_{\gamma,\rm iso}\simeq3.8\times10^{49}\,\mathrm{erg}$) point to a cocoon origin for the X-ray transient.
{Our results demonstrate that soft X-ray monitors, such as \textit{EP}, can detect early electromagnetic counterparts of  neutron star mergers, thereby rapidly localizing these events and enabling multi-messenger follow-up observations.}

\end{abstract}




\maketitle

\paragraph{Introduction.---}\hspace{-1em} Neutron star (NS) mergers are
sources of gravitational waves and progenitors of gamma-ray bursts (GRBs), as confirmed by the observations of GW170817 associated with GRB\,170817A \citep{Abbott2017a, Abbott2017b}. To localize such events quickly and to carry out multi-messenger follow-up, an early electromagnetic counterpart needs to be identified. The obstacle is that their gamma-ray bursts are strongly beamed \citep{Burrows2006,Troja2016}: only observers viewing the system nearly along the jet axis can detect them. In most NS mergers, the jet points away from Earth, and the prompt GRB is missed.
GW170817 was a rare exception: its proximity allowed weak gamma-ray emission from an off-axis jet to be detected \citep{Goldstein2017ApJ, Troja2017,Mooley2018}.
The key problem is therefore to discover a prompt,  less-collimated counterpart capable of triggering rapid follow-up for the majority of NS mergers.

When an NS merger launches a relativistic jet, the jet must first traverse the surrounding ejecta and only then breaks out. During this process, shocks at the jet head deposit energy into the ambient material and create a hot cocoon around the jet \citep{Nagakura2014,Lazzati2017,Hamidani2021,HamidaniIoka2023Breakout}. This resembles cocoon formation in long GRBs propagating inside stellar envelopes \citep{Nakar2017cocoon,Zheng2026a}. Following breakout, the shock-heated cocoon material continues to expand as a whole, and its stored thermal energy is later released at much larger radii through cooling and photon diffusion, producing a short-lived,  softer X-ray signal \citep[e.g.,][]{Lazzati2017,Gottlieb2018,WangHuang2018,HamidaniIoka2023Cooling,Zheng2026b}. Due to its wide-angle nature, the cocoon emission can potentially serve as the less collimated counterpart for triggering rapid follow-up   of NS mergers. However, such X-ray cocoon-cooling emission from NS mergers has not yet been identified.

The launch of the {\em Einstein Probe} (\textit{EP}) provides a new opportunity to search for such signals. Its Wide-field X-ray
Telescope (WXT) is designed to monitor a large fraction of the sky in the soft X-ray band (0.5--4~keV) \citep{Yuan2022, Yuan2025}.
Among the diverse extragalactic fast X-ray transients (EFXTs) detected by \textit{EP} \citep{Zhang2026EFXTinprep}, only a few candidate NS mergers were identified \citep[e.g.,][]{Becerra2026,Yin2026,ElKabir2026}. Prompt soft X-ray emission was associated with the luminous short GRB\,250704B \citep{Li2026}. However, its high prompt gamma-ray luminosity suggests a line of sight within or near the bright jet core. X-ray emission lasted 560\,s and is attributed to a long-lived central engine \citep{Li2026}.
In this {\it Letter}, we report the \textit{EP} detection of a soft X-ray transient, EP251021b, which has an unusually short duration.
Its duration in the 0.5--4~keV band is $T_{90,X}\sim 20$~s, shorter than that of any of the 105 EFXTs detected by \textit{EP} up to 2025 August 31 \citep{Wu2026},
whose durations range from 30~s to 2~ks.
We find that the observed X-ray duration and inferred luminosity are consistent with the characteristic scales expected for cocoon cooling following an NS merger.
At the time of EP251021b, however, none of the LIGO and Virgo detectors was observing \footnote{\url{https://gwosc.org/detector_status/day/20251021/}}.

\begin{figure}[t]
    \centering
    \includegraphics[width=0.49\textwidth]{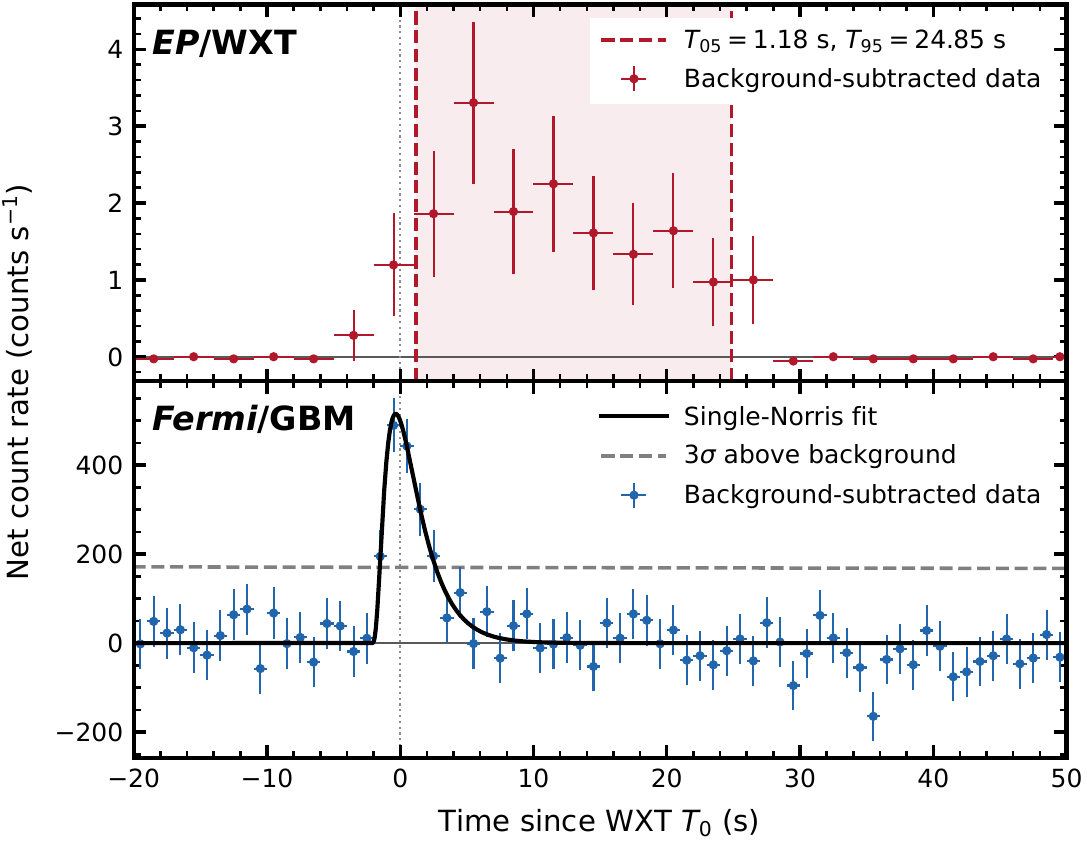}
    \caption{\textbf{Prompt emission of EP251021b.} Background-subtracted \textit{EP}/WXT (top; 0.5--4~keV) and \textit{Fermi}/GBM (bottom; 8--900~keV) light curves relative to the WXT $T_0$, shown in 3-s and 1-s bins, respectively. The black curve is the best-fitting Norris pulse model, the horizontal dashed line marks the $3\sigma$ detection threshold, and the red vertical lines indicate $T_{05}$ and $T_{95}$ ($T_{90, X}=23.7$~s).
    }
    \label{fig:prompt_lc}
\end{figure}

\begin{figure}[t]
\includegraphics[width=\columnwidth]{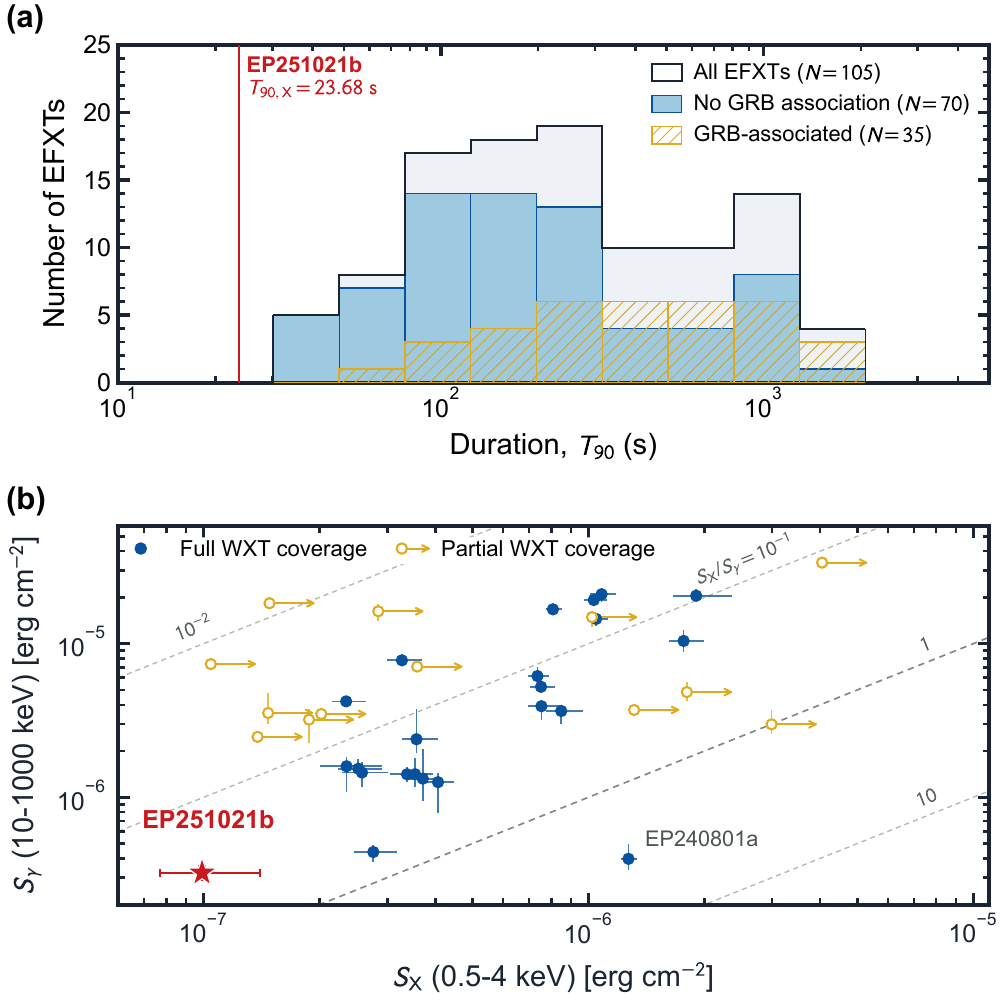}
\caption{\textbf{Comparison between EP251021b and other EFXTs detected by \textit{EP} up to 2025 August 31~\cite{Wu2026}.}
\textbf{(a)} $T_{90}$ distribution. Blue and hatched gold histograms denote events without and with GRB associations, respectively, and the black outline shows the full sample. The red line marks EP251021b ($T_{90,X}=23.7$~s). 
\textbf{(b)} Gamma-ray fluence (10--1000~keV) versus soft X-ray fluence
(0.5--4~keV) for the GRB-associated EFXTs \citep{Yang2026inprep}.}
\label{fig:prompt_context}
\end{figure}

\paragraph{Discovery.---}\hspace{-1em}\textit{EP}/WXT detected the soft X-ray transient EP251021b  at $T_0 = \mathrm{2025\mbox{-}10\mbox{-}21\ 14{:}28{:}12.160\ UTC}$, 
with a duration of $T_{90,X}=23.7\pm1.6$ s (0.5--4 keV; Fig.~\ref{fig:prompt_lc}).
As shown in Fig.~\ref{fig:prompt_context}a, this is one of the shortest duration EFXTs detected to date. The time-integrated 0.5--4 keV  spectrum over the
$T_{90,X}$ interval is best described by an absorbed power law with a photon index of
$\Gamma_{X}=2.4^{+0.7}_{-0.6}$, while an absorbed blackbody with $kT=0.4\pm0.1$\,keV is not excluded by the Bayesian information criterion (BIC; $\Delta{\rm BIC} = 3.9$, Table~\ref{tab:methods_spectral_results}).

The analysis of simultaneous 
\textit{Fermi}/Gamma-ray Burst Monitor (GBM) observations revealed a weak,  untriggered gamma-ray burst (GRB\,251021A) temporally and spatially associated with the event \citep{GCN42379}. The emission consists of a single pulse occurring around $T_0$ and has a duration of $T_{90,\gamma}=6.2^{+1.7}_{-1.2}$ s (8--900 keV; Fig.~\ref{fig:prompt_lc}). 
The same pulse fit gives $T_{90}=5\pm2$~s in the 50--300~keV band of the GBM catalog \citep{vonKienlin2020}. Although the central value exceeds the conventional 2-s threshold, the catalog duration distribution gives a $\sim30\%$ probability that GRB\,251021A belongs to the short GRB population. The simultaneous WXT--GBM spectrum restricted to $T_{90,\gamma}$ is best described by a cutoff power law, with a photon index of $\Gamma_{\rm l}=0.8\pm0.2$ and an observed peak energy of $E_{\mathrm{p}}=28\pm4\,\mathrm{keV}$ (Fig.~S2 in the Supplemental Material \citep{SupplementalMaterial}). 
EP251021b has the lowest fluence in both
the soft X-ray and gamma-ray bands among the GRB-associated EFXT sample shown in
Fig.~\ref{fig:prompt_context}b.

\paragraph{Multi-wavelength follow-up observations.---}\hspace{-1em}Follow-up observations with \textit{EP}'s Follow-up X-ray Telescope (FXT) began on 2025 October 22 at
04:41:25 UTC ($T_0$+14.2~h) and revealed an
uncataloged X-ray source within the WXT localization region
\citep{GCN42377}. Our analysis of the first FXT observation gives
$(\mathrm{R.A.},\mathrm{Dec.})=(306.7452^\circ,-38.3045^\circ)$
(J2000), with an uncertainty of $9^{\prime\prime}$
in radius (90\% confidence level) \citep{SupplementalMaterial}.
The source was detected above $3\sigma$ in the FXT data at 0.6, 1.6, and 3.4 days after $T_0$.
A joint absorbed power-law fit to the three 0.3--10~keV spectra, with $\Gamma_X$ and $N_{\rm H,z}$ tied across epochs, gives $\Gamma_X = 2.4 \pm 0.3$ (Table~\ref{tab:methods_spectral_results}). The flux fades as $F_{X}\propto t^{-\alpha_t}$ with $\alpha_t=1.5\pm0.2$, as expected for the GRB afterglow.
The $3\sigma$ upper limit from the combined observations at 9.3 and 10.3~d, $F_{0.3-10\,\rm keV} < 2.8 \times 10^{-14}$~erg~cm$^{-2}$~s$^{-1}$, agrees with the extrapolated decay.

Optical follow-up identified a fading counterpart within the FXT error circle, at $\mathrm{R.A.} = 20^{\mathrm{h}}26^{\mathrm{m}}58.82^{\mathrm{s}}$,
$\mathrm{Dec.} = -38^{\circ}18'13.0''$ (J2000; $1\sigma$ uncertainty
$0.1''$), refining the FXT localization to sub-arcsecond precision.
It was first detected at $T_0+10.1$~h by the Thai Robotic Telescope at Cerro Tololo
(TRT-CTO) with $r=21.9\pm0.1$ mag (AB magnitudes are used throughout), while BOOTES-7 imaging beginning at $T_0+13.5$~h yielded only an upper limit of 20.1~mag \citep{GCN42378, Castro-Tirado2023_obs, Hu2023_obs}. \textit{SVOM}/VT
detected the same source at a mean epoch of 30.8~h \citep{GCN42393}.
Our refined photometry gives $m_{\mathrm{VT,B}}=23.4\pm0.3$ mag and
$m_{\mathrm{VT,R}}=22.7\pm0.2$ mag.
Sun avoidance precluded further VT observations. At 1.4~d, VST/OmegaCAM measured $r=23.3\pm0.1$ mag.

Following the identification of the optical counterpart, we carried out radio follow-up observations with the Australia Telescope Compact Array (ATCA) on 2025 December 30. No significant radio counterpart was detected at 8.4 GHz. The image rms was $10\,\mu\mathrm{Jy\,beam^{-1}}$, corresponding to a $3\sigma$ flux-density upper limit of $F_\nu(8.4\,\mathrm{GHz})<30\,\mu\mathrm{Jy}$.


\begin{figure*}
\centering
    \includegraphics[width=\textwidth]{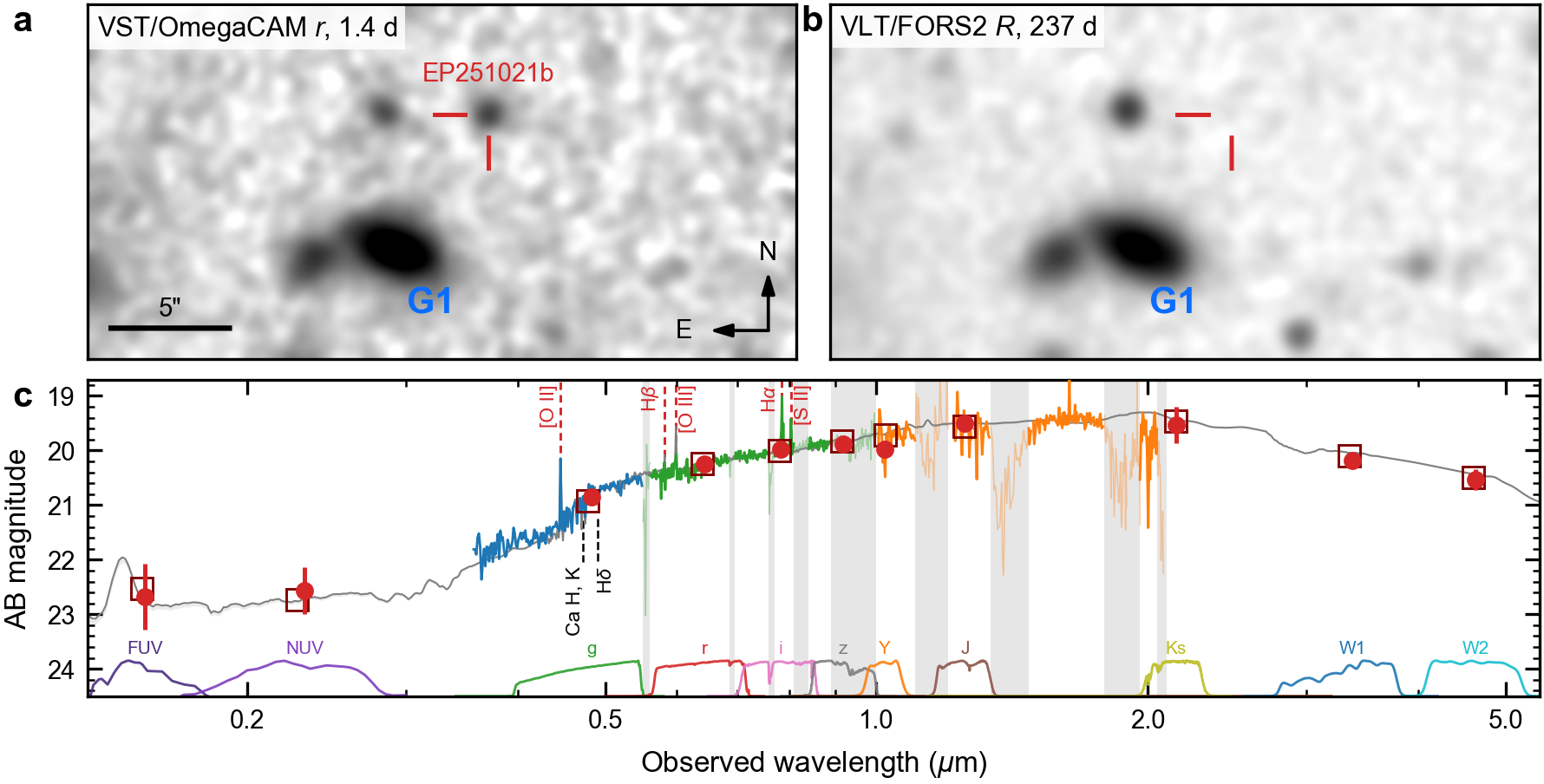}
    \caption{\textbf{The field of EP251021b/GRB 251021A.} 
    \textbf{(a)} VST/OmegaCAM $r$ image at 1.4~d, showing the optical afterglow (red ticks).
    \textbf{(b)} VLT/FORS2 $R_{\rm SPECIAL}$ image of the same field at 237~d, in which no source is detected at the afterglow position to $R > 26.8$~AB ($3\sigma$). G1 lies $6.9''$ (23.3~kpc in projection) to the south-east. 
    \textbf{(c)} Spectral energy distribution of G1, corrected for Galactic extinction: archival photometry (red circles), the best-fit Prospector model (gray line) and its model photometry (dark red squares). The X-shooter spectrum (UVB blue, VIS green, NIR orange) is scaled to the photometry with one constant per arm; gray bands mark the telluric ranges excluded from the fit. Emission (red) and absorption (black) lines are marked at the common redshift $z = 0.19604$, and zooms on the lines are shown in the Supplemental Material \citep{SupplementalMaterial}. The normalized transmission curves of the filters are drawn along the bottom.
    }
    \label{fig:host}
\end{figure*}

\paragraph{Host galaxy.---}\hspace{-1em}
An upper limit to the source's distance
comes from the afterglow spectral energy distribution (SED), which shows no Lyman absorption. This limits the redshift to $z < 3.3$ (95\% confidence; Supplemental Material \citep{SupplementalMaterial}).
However, at the position of the optical counterpart, deep VLT/FORS2 imaging obtained 237 days after the trigger reveals no underlying source down to $R > 26.8$ AB ($3\sigma$; Fig.~\ref{fig:host}b).

The nearest plausible host is the galaxy G1, $6.9''$ from the transient, for which our VLT/X-shooter spectroscopy gives a redshift of $z = 0.19604 \pm 0.00004$ (Fig.~\ref{fig:host}), with a chance coincidence probability of $P_{\rm cc} \approx 3$\% (Supplemental Material \citep{SupplementalMaterial}). At this redshift, the separation corresponds to a projected offset of $23.3\pm0.3$~kpc, about 6.5 half-light radii ($r_{\rm e} = 3.6$~kpc).
This separation exceeds the measured offsets in the long GRB sample, but falls within the large-offset tail of the short GRB distribution (Fig.~\ref{fig:host_offset_cdf} in the End Matter).




G1 is a disk galaxy with a stellar mass of $\log(M_\star/M_\odot) \simeq 9.5$, a star-formation rate of ${\rm SFR} \simeq 0.2$--$0.3\,M_\odot\,{\rm yr}^{-1}$, a gas-phase metallicity of $Z \simeq 0.8\,Z_\odot$, little dust and a rotating gas disk with $v_{\rm rot} \gtrsim 115$~km\,s$^{-1}$ (Fig.~\ref{fig:host}; Supplemental Material \citep{SupplementalMaterial}). If G1 is the host, the burst occurred in its halo, well outside the highly inclined stellar disk. This configuration is naturally produced by a compact object binary that received a natal kick of order $100$~km\,s$^{-1}$ and merged $\gtrsim 200$~Myr after its formation, consistent with previous studies of the kick velocities and the merger delay time \citep{Fong2013,Church2011,Zevin2022}. At the redshift of G1, the FORS2 limit is also 1.6\,mag fainter than the prototypical GRB supernova SN\,1998bw at the same epoch \citep{Clocchiatti2011}, and a 1998bw-like supernova is excluded for $z < 0.45$.


Combining the projected offset, the deep FORS2 upper limit, and the afterglow constraint on the redshift,
we find that a G1-associated merger is preferred over a collapsar in an undetected host (posterior probability for the merger $\approx97\%$ under equal prior odds; see Supplemental Material \citep{SupplementalMaterial}). We therefore adopt G1 as the host and use $z=0.196$ hereafter.

\begin{figure}[t]
\includegraphics[width=\columnwidth]{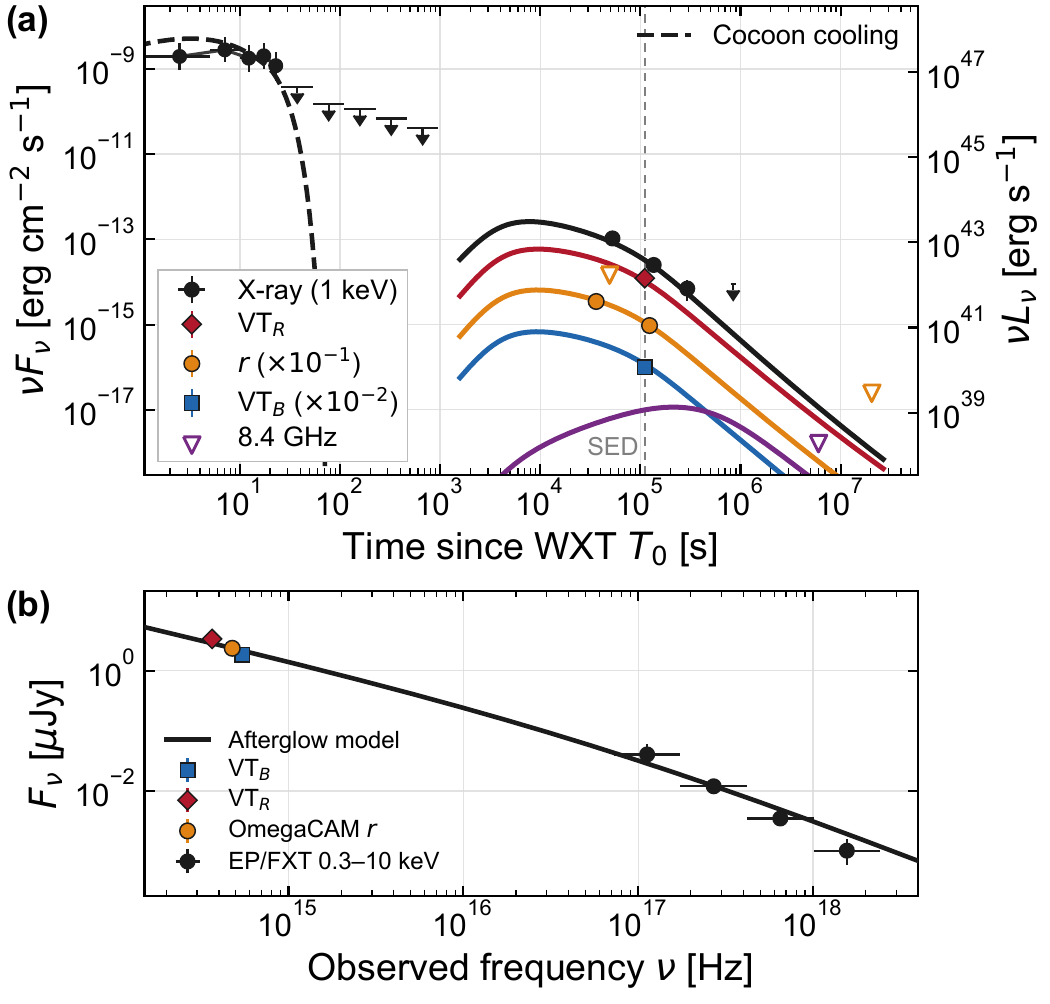}
\caption{\textbf{Prompt X-ray emission and broadband afterglows of EP251021b.}
\textbf{(a)} The dashed curve shows the cocoon cooling emission (assuming $E^c_{k,\rm iso}=6\times10^{50}\,\mathrm{erg}$, $\Gamma_c=6.5$). The solid curves show the best fit to the afterglow light curves with a Gaussian structured-jet model ($E_{k,\rm iso}(0)=2.9\times10^{51}\,\mathrm{erg}$, $\theta_c=2.0^\circ$, $p=2.3$, $n=1.4\times10^{-2}\,\mathrm{cm^{-3}}$, $\epsilon_B=3.9\times10^{-2}$).
The $r$-band data are from TRT and VST/OmegaCAM; open triangles are $3\sigma$ upper limits from VLT/FORS2, BOOTES-7 and ATCA.
\textbf{(b)} Afterglow SED at $\simeq1.3$~d (vertical line in panel a), with the other optical data and the FXT spectrum rescaled to this epoch.}
\label{fig:afterglow_lc}
\end{figure}

\paragraph{Interpretation and implications.---}\hspace{-1em} EP251021b has a particularly short duration in soft X-rays. The associated GRB\,251021A has an unusually low isotropic-equivalent gamma-ray energy, $E_{\gamma,\rm iso}\simeq4\times10^{49}\,\mathrm{erg}$, roughly a factor of 40--50 below the medians of observed short GRB samples \citep{Fong2015,RoucoEscorial2023}. In the $E_{\mathrm{p},z}$--$E_{\gamma,\rm iso}$ plane \citep{Amati2002}, the burst lies at the edge of the $3\sigma$ intrinsic scatter band for each of the short  and long-GRB populations (Fig.~\ref{fig:amati} in the End Matter). By contrast, the merger-driven GRB\,250704B released $E_{\gamma,\rm iso}\simeq3\times10^{51}\,\mathrm{erg}$ and showed $\sim560$~s of soft X-ray emission \citep{Li2026}, including an extended bump that may arise from magnetar-wind dissipation, as proposed by \cite{Zhang2013_merger}.

Numerical simulations show that after jet breakout from the ejecta, the outflow has an angular energy profile with (1) an energetic, nearly uniform core extending to $\theta\sim2^\circ$--$3^\circ$, followed by a steep decline in isotropic-equivalent energy over $\theta\sim3^\circ$--$10^\circ$, and (2) a broader cocoon whose energy declines more gradually over $\theta\sim10^\circ$--$40^\circ$ \citep{Lazzati2017,Zheng2026b}. The low gamma-ray energy of GRB\,251021A is consistent with a sightline just outside the bright core of a structured jet, where the energy per unit solid angle is lower \citep{Salafia2015,Troja2018}. 
The unusually short  X-ray duration of $\sim20$~s agrees well with the timescale predicted by the cocoon cooling emission, as quantified below. Together, these properties suggest a structured jet viewed slightly off-axis and surrounded by a cooling cocoon.

The cocoon in an NS merger typically has an isotropic-equivalent  energy of $E^c_{\rm iso}\simeq  10^{50} \, {\rm erg}$ at small angles (e.g., $\theta\sim10^{\circ}$) and a  Lorentz factor of  $\Gamma_c\sim 10$ \citep{Lazzati2017,Zheng2026b}. The jet  breaks out from the NS merger
ejecta at a typical radius of $R_{\rm bo}\sim 10^{10}{\, \rm cm}$.
Initially, the cocoon is dominated by thermal energy, but adiabatic expansion quickly converts nearly all of it into kinetic energy. During this process, the comoving thermal energy decreases as $E'_{\rm th}\propto(V'_c)^{-1/3}$, where $V'_c$ is the comoving cocoon volume.
The expansion also reduces the cocoon optical depth. At $\tau_c\simeq\beta_c^{-1}\simeq1$ (where $\beta_c c$ is the cocoon expansion speed), the photon diffusion timescale becomes comparable to the expansion timescale, allowing thermal radiation to escape efficiently. The corresponding diffusion radius is \citep{Zheng2026b}
\begin{equation*}
\begin{aligned}
R_{\rm diff}
&=\sqrt{\kappa E^c_{k,\rm iso}/(4\pi\Gamma_c c^2)}\\
&\simeq10^{13}(\kappa/0.2\,{\rm cm^2\,g^{-1}})^{1/2}(E^c_{k,\rm iso,50})^{1/2}\Gamma_{c,1}^{-1/2}\,{\rm cm}.
\end{aligned}
\end{equation*}
Here $\kappa$ is the opacity and $E^c_{k,\rm iso}$ is the isotropic-equivalent kinetic energy of the cocoon. We use $Q_x\equiv Q/10^x$ in cgs units.

The remaining thermal energy is then released on a timescale of $t_{\rm diff}\simeq R_{\rm diff}/(\Gamma_c^2 c)$, giving a peak time of $t_{\rm p}\simeq3\,{\rm s}\,(E^c_{k,\rm iso,50})^{1/2}\Gamma_{c,1}^{-5/2}$ for $\kappa=0.2\,{\rm cm^2\,g^{-1}}$ \citep{Zheng2025EP240414}. In the observer's frame, the isotropic-equivalent thermal energy available at the diffusion radius is \citep{Nakar2017cocoon,Zheng2025EP240414}
\begin{equation*}
E^c_{\rm th,iso}(R_{\rm diff})
=\Gamma_c E_{\rm th,iso}^{\prime\,c}(R_{\rm bo})
\left[\frac{V'_c(R_{\rm bo})}{V'_c(R_{\rm diff})}\right]^{1/3}.
\end{equation*}
So the peak luminosity of the cocoon cooling emission is
\begin{equation*}
\begin{aligned}
L_{\rm p}
&\sim E^c_{\rm th,iso}(R_{\rm diff})/t_{\rm diff}\\
&\sim5\times10^{47}\,{\rm erg\,s^{-1}}\,
R_{\rm bo,10}\Gamma_{c,1}^{13/3}.
\end{aligned}
\end{equation*}
The corresponding effective temperature is
\begin{equation*}
\begin{aligned}
k_{\rm B}T_{\rm eff}
&=k_{\rm B}[\Gamma_c^2 L_{\rm p}/(4\pi R^2_{\rm diff}\sigma_{\rm SB})]^{1/4}\\
&=0.4 {\rm \, keV}\, (E^c_{k,\rm iso,50})^{-1/4}
R_{\rm bo,10}^{1/4}\Gamma_{c,1}^{11/6}.
\end{aligned}
\end{equation*}
Note that the observed duration could be longer than the peak time $t_{\rm p}$ due to the emission tail \citep{Zheng2026a}.
The soft X-ray emission of EP251021b, with an observed duration of $\sim20$~s and a peak 0.3--10~keV luminosity of $\sim10^{48}\,\mathrm{erg\,s^{-1}}$ (Fig.~\ref{fig:afterglow_lc}a), is therefore in good agreement with the predicted cocoon cooling emission from a merger-origin GRB. Specifically, we find that the light curve of EP251021b can be modeled by the cocoon cooling emission for the parameter values of  $E^c_{k,\rm iso}=6\times10^{50}\,\mathrm{erg}$ and $\Gamma_c=6.5$ (Fig.~\ref{fig:afterglow_lc}a).
Although the WXT data cannot statistically distinguish between a blackbody and a power law, adopting a blackbody model yields a temperature of $kT=0.4\pm0.1\,\mathrm{keV}$, consistent with that expected from the cooling emission of the cocoon.

After breakout, the jet drives a forward shock into the circumburst
medium and decelerates, widening its beaming cone. We modeled the optical
and X-ray afterglow with a structured Gaussian jet and adopted a viewing angle
$\theta_{\rm obs}=2\theta_c$ to represent an off-axis geometry for the
weak GRB. The best-fit model has a core isotropic-equivalent kinetic energy
$E_{k,\rm iso}(0)=2.9\times10^{51}\,\mathrm{erg}$, a Gaussian core
angular scale $\theta_c=2.0^\circ$, an electron power-law
index $p=2.3$ and a circumburst number density
$n=1.4\times10^{-2}\,\mathrm{cm^{-3}}$ (see End Matter). The inferred core isotropic-equivalent kinetic energy is comparable to
the typical value for short GRBs \citep{Fong2015}. This model reproduces both the multi-wavelength afterglow light curves and the broadband spectrum
(Fig.~\ref{fig:afterglow_lc}).


{A comparison with other GRBs shows that the late-time optical and X-ray luminosities of EP251021b are lower than those of most long GRBs, but fall within the range observed for short GRBs at comparable rest-frame times (Fig.~\ref{fig:lc_comparison}). At a rest-frame time of $\sim1$~day, the optical luminosity is also comparable to that of representative kilonovae near their optical peaks (Fig.~\ref{fig:lc_comparison}a), although the limited optical observations do not allow us to separate a possible kilonova contribution from the afterglow emission.}

\begin{table*}[t]
    \centering
    \footnotesize
    \setlength{\tabcolsep}{3pt}
    \renewcommand{\arraystretch}{1.25}
    \caption{\textbf{High-energy spectral fitting results for EP251021b.} PL, BB and CPL denote power-law, blackbody and cutoff power-law models, respectively. The Galactic hydrogen column density was fixed at $N_{\mathrm{H,Gal}}=4.51\times10^{20}\,\mathrm{cm^{-2}}$ \citep{Willingale2013} for X-ray spectral fits. Unless otherwise stated, spectral parameters and fluxes are posterior medians with 16th--84th percentile uncertainties. Upper and lower limits are quoted at the $3\sigma$ level.}
    \label{tab:methods_spectral_results}
    
    \begin{tabular*}{\textwidth}{@{\extracolsep{\fill}}lccccccc@{}}
    \hline
    Model & $N_{\rm H,z}$ & $\Gamma_{\rm l}$ & $\Gamma_{\rm h}$ & $kT$ & $E_{\rm p}$ & ${\rm STAT}/{\rm dof}$ & ${\rm BIC}$ \\
    & $(10^{21}\,{\rm cm^{-2}})$ & & & (keV) & (keV) & & \\
    \hline
    \multicolumn{8}{l}{\textbf{WXT:} spectrum integrated over the $T_{90,X}$ interval (0.5--4 keV)} \\
    \hline
    PL & $3.2^{+2.5}_{-2.0}$ & $2.4^{+0.7}_{-0.6}$ & ---  & --- & --- & $42.3/36$ & $53.3$ \\
    BB & $0.7^{+1.0}_{-0.5}$ & --- & --- & $0.4\pm0.1$ & --- & $46.2/36$ & $57.2$ \\
    \hline
    \multicolumn{8}{l}{\textbf{WXT--GBM:} simultaneous spectra integrated over the $T_{90,\gamma}$ interval (0.5--4 and 8--900 keV)} \\
    \hline
    BB & $51.4^{+91.2}_{-42.3}$ & --- & --- & $7.1\pm0.8$ & --- & $114.6/119$ & $133.9$ \\
    CPL & $4.6^{+5.3}_{-3.1}$ & $0.8\pm0.2$ & --- & ---  & $28.3^{+4.2}_{-3.6}$ & $75.8/118$ & $99.8$ \\
    \hline
    \end{tabular*}
    
    
    \begin{tabular*}{\textwidth}{@{\extracolsep{\fill}}lcccccc@{}}
    \multicolumn{7}{l}{\textbf{FXT:} joint PL fit; 0.3--10 keV} \\
    \hline
    Epoch & Time & Net exposure & Modules & $N_{\rm H,z}$ & $\Gamma_X$ & $F_{0.3-10\,{\rm keV}}$ \\
    & (days) & (ks) & & $(10^{21}\,{\rm cm^{-2}})$ & & $({\rm erg\,cm^{-2}\,s^{-1}})$ \\
    \hline
    1 & $0.6$ & $2.3$ & FXTA+B & & & $(3.3^{+0.6}_{-0.5})\times10^{-13}$ \\
    2 & $1.6$ & $5.6$ & FXTA+B & $0.8^{+1.0}_{-0.6}$\textsuperscript{*} & $2.4\pm0.3$\textsuperscript{*} & $(7.9^{+1.9}_{-1.4})\times10^{-14}$ \\
    3 & $3.4$ & $8.4$ & FXTB & & & $(2.2^{+1.3}_{-1.1})\times10^{-14}$ \\
    4 & $9.8$ & $17.4$ & FXTA+B & $0.8$ (fixed) & $2.4$ (fixed) & $<2.8\times10^{-14}$ \\
    \hline
    \end{tabular*}
    
    \begin{minipage}{\textwidth}
    \raggedright\footnotesize
    \textsuperscript{*}  The intrinsic column density and photon index were tied across the spectra in the joint fit for the three FXT epochs.
    \end{minipage}
\end{table*}


\paragraph{Summary.---}\hspace{-1em}
Early electromagnetic counterparts are essential for rapidly localizing and characterizing gravitational-wave (GW) sources. Most NS mergers are expected to be viewed outside the bright jet core, where narrowly beamed prompt short GRB emission may fail to trigger gamma-ray detectors. An off-axis jet or cocoon shock breakout may produce weak gamma rays at large viewing angles, as proposed for GRB\,170817A \citep{Goldstein2017ApJ,Gottlieb2018Breakout}. Such detections are expected to be rare given \textit{Fermi}/GBM's nominal horizon of $\sim50$~Mpc for similar signals \citep{Goldstein2017ApJ,DellaValle2018}. By contrast, cocoon cooling is predicted to be visible over wider angles and detectable by \textit{EP}/WXT in soft X-rays out to hundreds of Mpc or even Gpc distances \citep{Zheng2026b}. EP251021b may be the first event consistent with cocoon cooling from an NS merger. Such transients could provide a route to identifying off-axis counterparts to future GW events. Under typical assumptions, the joint GW--WXT detection rate for cocoon cooling is roughly an order of magnitude higher than the GW--GBM rate for observers within the jet core (see End Matter). Rapid automated FXT follow-up of future events could identify a blackbody spectrum and test the cocoon cooling scenario.






\begin{acknowledgments}
This work is supported by the National Natural Science Foundation of China (grant Nos. 12333006 and 12121003) and the Fundamental Research Funds for the Central Universities (KG202502). C.-Y.D. is supported by the Nanjing University PhD Student Zhujian Program. 
E.T. and Y.-H.Y. are supported by the European Research Council through the Consolidator grant BHianca (grant agreement ID 101002761). This work is also supported by the National Key R\&D Program of China (grant Nos.~2024YFA161170* and 2024YFA1611700) and by the National Natural Science Foundation of China (grant Nos.~12494570, 12494571, 12494573 and 12133003). The authors are thankful for support from the Strategic Priority Research Program of the Chinese Academy of Sciences (grant Nos.~XDB0550401 and XDB0550100). A.J.C.-T. acknowledges support from the Spanish Ministry project PID2023-151905OB-I00 and Junta de Andaluc\'ia grant P20\_010168, and wishes to thank A. Maury for his support regarding the BOOTES-7 observations at the SPACE Observatory in San Pedro de Atacama (Chile). This work is based on data obtained with \textit{Einstein Probe}, a space mission supported by Strategic Priority Program on Space Science of Chinese Academy of Sciences, in collaboration with ESA, MPE and CNES (Grant No. XDA15310000), the Strategic Priority Research Program of the Chinese Academy of Sciences (Grant No. XDB0550200), and the National Key R\&D Program of China (2022YFF0711500). Based on observations collected at the European Organisation for Astronomical Research in the Southern Hemisphere under ESO programmes 114.27LW.016, 114.27LW.004 and 116.29H5.001, and on data obtained from the ESO Science Archive Facility. We thank the ESO staff for executing the observations of programme 114.27LW (PI: E.~Troja). This research has made use of \textit{Fermi}/GBM data obtained through the High Energy Astrophysics Science Archive Research Center (HEASARC), provided by NASA's Goddard Space Flight Center. \textit{SVOM} is a joint Chinese--French mission led by the China National Space Administration (CNSA), the French Space Agency (CNES) and the Chinese Academy of Sciences (CAS).
This research is based on observations (program ID: TRTC12C\_003) made with the Thai Robotic Telescope, which is operated by the National Astronomical Research Institute of Thailand (Public Organization). The Australia Telescope Compact Array is part of the Australia Telescope National Facility, which is funded by the Australian Government for operation as a National Facility managed by CSIRO. We acknowledge the Gomeroi people as the Traditional Owners of the Observatory site.
\end{acknowledgments}

\paragraph{Data availability.---}\hspace{-1em}The \textit{Fermi}/GBM data are publicly available from the High Energy Astrophysics Science Archive Research Center (HEASARC). The ESO data are available from the ESO Science Archive Facility under programmes 114.27LW.016, 114.27LW.004 and 116.29H5.001. The \textit{Einstein Probe} data are available from the Einstein Probe Science Center in accordance with the mission's data policy. Other data supporting the findings of this study are available from the corresponding authors upon reasonable request.

\clearpage

\nocite{esorex,swarp,esoreflex,GaiaCollaboration2023,LS,Yao2026,Troja2026,
Schlegel1998,Schlafly2011,Cardelli1989,
Norris2005,Band1997,Bhat2013,Feroz2009,Wilms2000,Schwarz1978,
Bloom2002,Becerra2023,KennicuttEvans2012,PettiniPagel2004,
Martin2005,Morrissey2007,McMahon2013,Marocco2021,
Prospector,Conroy2009,Conroy2010,Speagle2020,
Peng2010,Calzetti2000,Kauffmann2003,Pei1992,Meiksin2006,Menard2010,
Hjorth2012,Taggart2021,Schady2006,vanderHorst2015,Weaver2022,
Blanton2003,Willmer2006,ReddySteidel2009,Finkelstein2015,
Bloom2006,Berger2010,NicuesaGuelbenzu2021,Perley2012,Thoene2008}

\bibliographystyle{apsrev4-2}
\bibliography{apssamp}

\clearpage


\onecolumngrid
\begin{center}
    \large\bfseries End Matter
\end{center}
\twocolumngrid

\par\medskip
\noindent\textbf{Host-offset comparison.}
EP251021b lies $23.3\pm0.3$~kpc in projection from the center of G1, well outside the galaxy's stellar body. As shown in Fig.~\ref{fig:host_offset_cdf}, this separation exceeds the measured offsets in the plotted long-GRB sample, but falls within the large-offset tail of the short GRB distributions \citep{Blanchard2016Offsets,Fong2022Hosts,OConnor2022Offsets}. Such remote locations are consistent with compact-object binaries that migrate away from their birth sites before merging \citep{Fong2013,Church2011,Zevin2022}. The large offset from the most likely host galaxy G1 therefore favors a compact-object merger origin.

\begin{figure}[htbp]
    \centering
    \includegraphics[width=0.9\columnwidth]{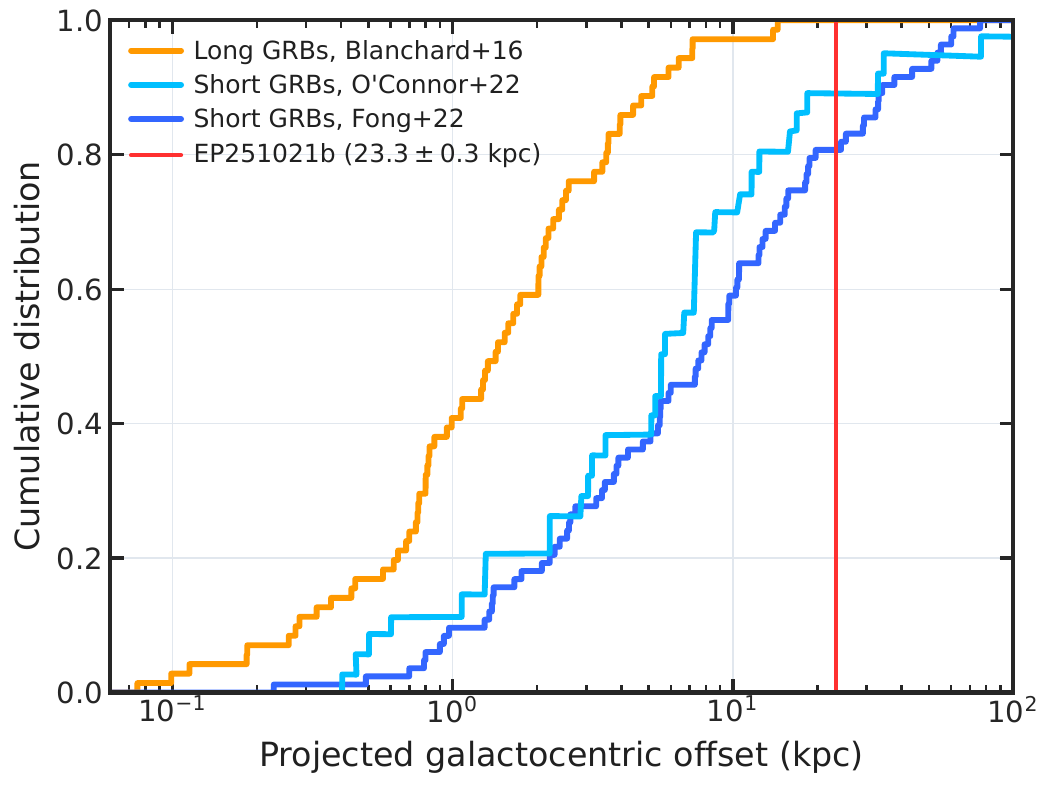}
    \caption{Cumulative distributions of projected galactocentric offsets for long and short GRBs. The orange and blue curves show the offset distributions of 71 long GRBs \citep{Blanchard2016Offsets} and 83 short GRBs \citep{Fong2022Hosts}, respectively. Events without offset measurements or with only upper limits are excluded. The cyan curve shows the short GRB offset distribution reported in Ref.~\cite{OConnor2022Offsets}. The red vertical line marks EP251021b at $23.3$~kpc from G1, its most likely host galaxy.}
    \label{fig:host_offset_cdf}
\end{figure}

\par\medskip
\noindent\textbf{Amati relation.}
To complement the host-offset comparison, we examined whether the prompt
emission favors a merger or a collapsar origin. Adopting the redshift of G1,
we compared the rest-frame spectral peak energy $E_{\mathrm{p},z}$ and
isotropic-equivalent gamma-ray energy $E_{\gamma,\rm iso}$ of EP251021b with
the relations fitted separately to long and short GRBs
\citep{Amati2002,ZhangBB2018NatCo,ZhangBB2018NatAs}. The burst lies at the edge of the $3\sigma$ intrinsic scatter band for each relation (Fig.~\ref{fig:amati}). Its location in this plane therefore does not, by itself,
distinguish between a merger and a collapsar origin.

\begin{figure}[htbp]
    \centering
    \includegraphics[width=0.92\columnwidth]{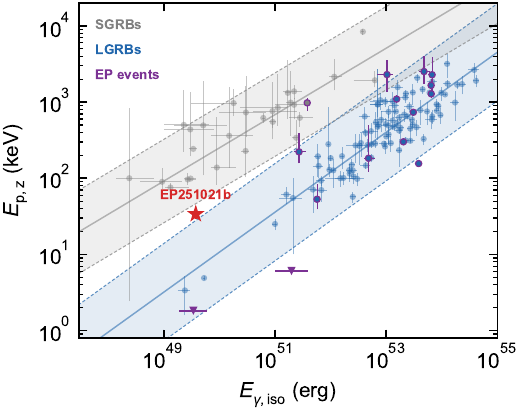}
    \caption{EP251021b in the $E_{\mathrm{p},z}$--$E_{\gamma,\rm iso}$ plane (data for other \textit{EP} sources from Refs.~\cite{Liu2025,Sun2025,Dai2026,Li2026,Yang2026inprep}). Solid lines and shaded regions show the best-fitting Amati relations and their $3\sigma$ intrinsic scatter.}
    \label{fig:amati}
\end{figure}

\par\medskip
\noindent\textbf{Comparison with GRBs and kilonovae.} We compared the optical constraints on EP251021b with GRB light curves and those of AT2017gfo, GRB\,060614, GRB\,211211A and GRB\,230307A \citep{Rossi2020, Yang2015, Troja2022,Levan2024,Yang2024}. For the GRB comparison, we used the sample in \cite{QuirolaVasquez2025}, based on the Kann compilations \citep{Kann2006,Kann2010,Kann2011,Nicuesa2012}. The light curves were compared at rest-frame times, with the EP251021b magnitudes corrected for distance and Galactic extinction. The GRB\,211211A and GRB\,230307A light curves include both afterglow and kilonova emission. Differences in passbands and the absence of a uniform $K$-correction limit the optical comparison to approximate luminosity scales.


For the X-ray comparison, we used \textit{Swift} Burst Analyser BAT/XRT light curves \citep{Evans2010} for GRBs with cataloged redshifts. GRBs were classified as short ($T_{90}<2$~s) or long ($T_{90}\geq2$~s) based on their observer-frame $T_{90}$. We converted times to the source rest frame and applied spectral $K$-corrections to calculate rest-frame 0.3--10~keV luminosities.

\par\medskip
\noindent\textbf{Cocoon modeling.}
We model the cocoon cooling emission as a single coasting shell with the light-curve shape
of Ref.~\cite{Piro2021}, following Ref.~\cite{Zheng2025EP240414}. With
$E^c_{k,\rm iso}=6\times10^{50}\,\mathrm{erg}$, $\Gamma_c=6.5$ and an effective
$R_{\rm bo}=5\times10^{10}\,\mathrm{cm}$, it reproduces the WXT light curve
(Fig.~\ref{fig:afterglow_lc}a).

\par\medskip
\noindent\textbf{Broadband afterglow modeling.} We modeled the optical and X-ray emission as
forward-shock synchrotron radiation from a relativistic
outflow in a uniform circumburst medium, using
\textsc{VegasAfterglow} \citep{Wang2026VegasAfterglow}.
The jet has a Gaussian angular structure,
\begin{align}
\frac{{\rm d}E_k}{{\rm d}\Omega}(\theta)
&=\frac{E_{k,\rm iso}(0)}{4\pi}
\exp\left(-\frac{\theta^2}{2\theta_c^2}\right),\\
\Gamma_0(\theta)-1
&=[\Gamma_0(0)-1]
\exp\left(-\frac{\theta^2}{2\theta_c^2}\right),
\end{align}
where $\theta$ is measured from the jet axis,
$\theta_c$ is the core angle and $\Gamma_0$ is the initial Lorentz factor.

We included synchrotron self-absorption and neglected lateral spreading, reverse-shock emission and inverse-Compton emission. Given the limited observational constraints, we fixed three parameters at commonly adopted values: $\Gamma_0(0)=100$, $\epsilon_e=0.1$ and $\xi_e=1$. Here $\epsilon_e$ is the fraction of post-shock internal energy in accelerated electrons, and $\xi_e$ is the fraction of electrons accelerated. Based on the discussion in the main text, a slightly off-axis structured jet produces the weak gamma-ray emission, and cocoon cooling accounts for the duration, energetics and spectrum of the soft X-ray transient. We therefore consistently adopt a representative off-axis geometry with $q=\theta_{\rm obs}/\theta_c=2$. The five free parameters were the core isotropic-equivalent kinetic energy $E_{k,\rm iso}(0)$, the external number density $n$, the magnetic energy fraction $\epsilon_B$, the electron power-law index $p$ and the core angular scale $\theta_c$. We used log-uniform priors over $4\times10^{49}<E_{k,\rm iso}(0)/\mathrm{erg}<4\times10^{52}$, $10^{-4}<n/\mathrm{cm^{-3}}<10$ and $10^{-3}<\epsilon_B<10^{-1}$. We adopted uniform priors over $2.0<p<3.5$ and $0.005<\theta_c/\mathrm{rad}<0.1$.

We sampled the posterior distribution using the Markov chain Monte Carlo (MCMC) sampler \texttt{emcee} \citep{ForemanMackey2013}; the marginal distributions are shown in the Supplemental Material \citep{SupplementalMaterial}.
The posterior medians and 16th--84th percentile ranges are
$\log_{10}[E_{k,\rm iso}(0)/\mathrm{erg}]=51.6^{+0.5}_{-0.3}$,
$\log_{10}[n/\mathrm{cm^{-3}}]=-1.1^{+1.1}_{-1.3}$,
$\log_{10}\epsilon_B=-2.1^{+0.7}_{-0.6}$,
$p=2.4^{+0.2}_{-0.2}$ and
$\theta_c=2.5^{+1.1}_{-1.0}\,\mathrm{deg}$
(corresponding to $\theta_{\rm obs}=5.1^{+2.2}_{-2.0}\,\mathrm{deg}$
for the fixed ratio $q=2$). We note that the curves in Fig.~\ref{fig:afterglow_lc} use the best-fit parameters, corresponding to the MCMC sample with the highest posterior probability, rather than the marginal posterior medians. Despite the weak prompt gamma-ray emission, the inferred core kinetic energy is comparable to the median isotropic-equivalent kinetic energies of short GRBs, a few times $10^{51}\,\mathrm{erg}$ \citep{Fong2015}. The broad posterior on $n$ permits low-density solutions consistent with the tenuous environment expected at the burst's large projected offset from its candidate host.

\par\medskip
\noindent\textbf{Joint GW and X-ray detection prospects.}
We consider a bipolar jet–cocoon outflow aligned with the binary orbital axis. We assume that bright gamma-ray emission is concentrated within $3^\circ$ of either jet axis, while cocoon X-ray emission spans viewing angles of $\sim10^\circ$–$40^\circ$.
For typical jet and cocoon luminosities in short GRBs, their detection horizons are comparable to or greater than LIGO's projected O4/O5 binary neutron star (BNS) ranges of $\sim 160$--$330$~Mpc \citep{Abbott2020ObservingScenarios}. We therefore treat both components as detectable throughout the GW volume \citep{Zheng2026b}. The estimated joint detection rate is
\begin{equation}
\dot N_{\rm GW+EM}
=
\frac{4\pi}{3}R_{\rm BNS}f_{\rm GW}D_{\rm range}^{3}
C_{\rm EM}P_{\rm EM},
\end{equation}
where $R_{\rm BNS}$ is the local BNS merger rate density, $D_{\rm range}$ is the volume-equivalent GW range, $f_{\rm GW}$ is the GW duty cycle, $C_{\rm EM}$ accounts for the sky coverage and duty cycle of the electromagnetic instrument, and $P_{\rm EM}$ is the probability of the adopted viewing-angle interval, estimated using a single-detector approximation to GW inclination selection \citep{Schutz2011}.

Taking $C_{\rm GBM}=0.6$ \citep{Howell2019} and $C_{\rm WXT}\simeq0.047$ \citep{Sun2025,Cheng2026WXTCalibration}, we find that about $0.3\%$ of GW-detected BNS mergers would also be detected by GBM through prompt gamma-ray emission viewed within the jet core, and about $2.4\%$ by WXT through cocoon cooling emission. For $R_{\rm BNS}=100\,{\rm Gpc^{-3}\,yr^{-1}}$ and $f_{\rm GW}=0.7$, the corresponding joint detection rates are $0.003$--$0.006\,{\rm yr^{-1}}$ for GBM and $0.03$--$0.05\,{\rm yr^{-1}}$ for WXT at $D_{\rm range}=160$--$190$~Mpc, increasing to $0.03$ and $0.3\,{\rm yr^{-1}}$, respectively, at the projected A+ range of $330$~Mpc \citep{Abbott2020ObservingScenarios}. The joint GW--WXT detection rate for cocoon cooling emission is thus roughly an order of magnitude higher than the GW--GBM rate for observers within the jet core.

\par
\onecolumngrid




\noindent
\begin{minipage}{\textwidth}
    \vspace*{17pt}
    \centering
    \includegraphics[width=0.92\linewidth]{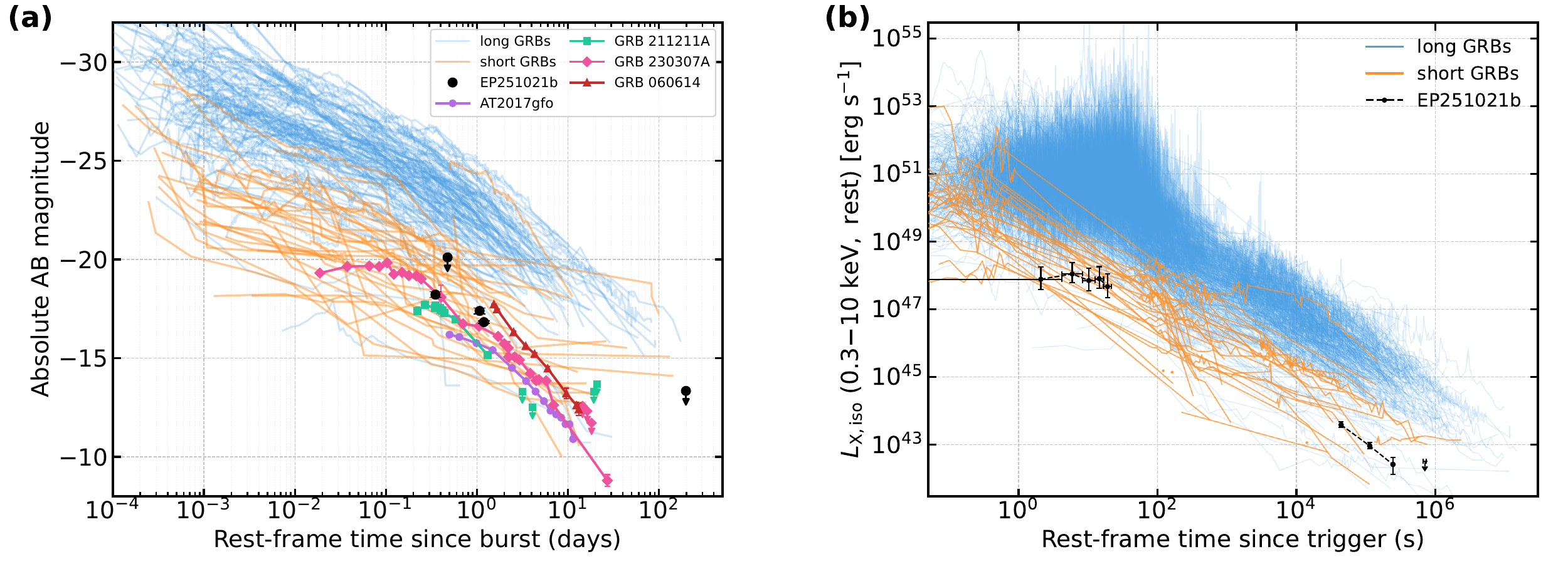}

    \captionof{figure}{%
    \textbf{Optical and X-ray emission of EP251021b in comparison with GRBs and kilonovae.}
    \textbf{(a)} Rest-frame optical light curve of EP251021b compared with long and short GRBs and with AT2017gfo, GRB\,211211A, GRB\,230307A and GRB\,060614 \citep{Rossi2020,Troja2022,Yang2024,Levan2024,Yang2015}. Magnitudes are absolute AB and corrected for Galactic extinction.
    \textbf{(b)} X-ray light curve of EP251021b compared with the \textit{Swift} GRB afterglow population. Downward arrows indicate $3\sigma$ upper limits.}
    \label{fig:lc_comparison}
\end{minipage}

\par\medskip
\twocolumngrid

\clearpage
\onecolumngrid
\begin{center}
    {\large\bfseries Supplemental Material for ``A fast X-ray transient consistent with the cocoon emission from a neutron star merger''}
\end{center}
\vspace{0.5em}
\twocolumngrid
\renewcommand{\theHfigure}{S\arabic{figure}}
\renewcommand{\theHtable}{S\arabic{table}}
\renewcommand{\theHequation}{S\arabic{equation}}
\renewcommand{\theHsection}{S\arabic{section}}

\setcounter{secnumdepth}{3}
\setcounter{figure}{0}
\setcounter{table}{0}
\setcounter{equation}{0}

\renewcommand{\thefigure}{S\arabic{figure}}
\renewcommand{\thetable}{S\arabic{table}}
\renewcommand{\theequation}{S\arabic{equation}}

\section{Observations and data reduction}
\label{sec:obs}
\subsection{X-ray observations}
The Wide-field X-ray Telescope (WXT) aboard \textit{Einstein Probe} (\textit{EP}) uses
lobster-eye micro-pore optics to monitor the sky in the 0.5--4~keV
band, with an instantaneous field of view of $\sim3{,}850\,\mathrm{deg}^2$
as measured during ground calibration \citep{Cheng2026WXTCalibration}.
WXT detected EP251021b on 2025 October 21 at
14:28:12.160 UTC ($T_0$), followed by an on-board
trigger at 14:28:28 UTC \citep{GCN42377}. The WXT data were reduced using the WXT Data Analysis
Software (WXTDAS) and the associated calibration database,
following the standard screening procedures.
Events with grades 0--12 were retained.
Source light curves and spectra were extracted from a
circular region of radius approximately $9.1$ arcmin.
The background was estimated from a concentric annulus
with inner and outer radii of approximately $18.3$ and
$36.6$ arcmin, respectively.
An ancillary response was generated for each source spectrum,
and the redistribution matrix was taken from the
calibration database.

\begin{figure*}[t]
    \centering
    \begin{overpic}[width=0.49\textwidth]{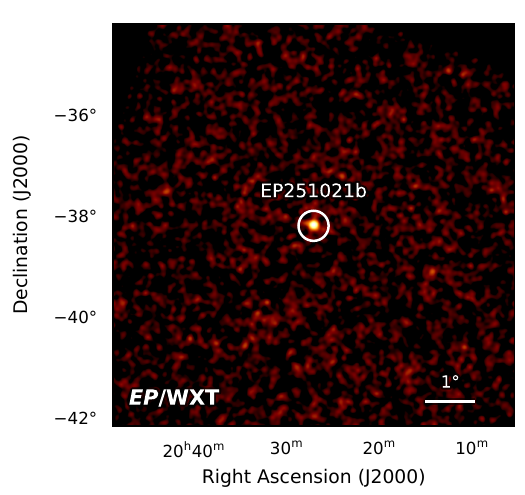}
        \put(3,93){\textbf{(a)}}
    \end{overpic}
    \hfill
    \begin{overpic}[width=0.49\textwidth]{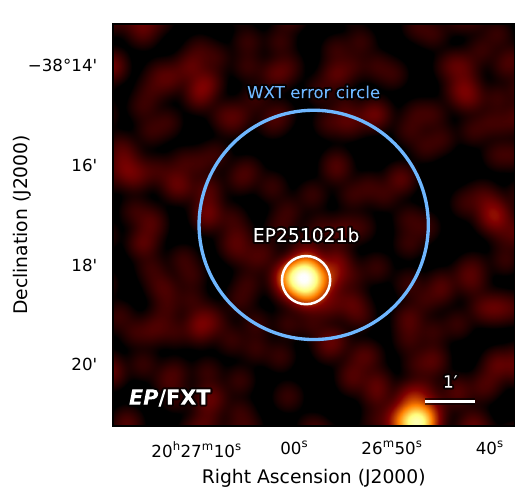}
        \put(3,93){\textbf{(b)}}
    \end{overpic}
    \caption{\textbf{\textit{Einstein Probe} X-ray images of EP251021b.}
    \textbf{(a)} WXT image of the field containing EP251021b, with the transient marked by the white circle.
    \textbf{(b)} Combined FXT-A and FXT-B image of the source field. The blue circle indicates the 90\% WXT localization region, while the white circle marks the FXT position. Coordinates are given in the J2000 system.}
    \label{fig:image}
\end{figure*}

Follow-up observations with the \textit{EP} Follow-up X-ray Telescope
(FXT) began on 2025 October 22 at 04:41:25 UTC and identified
an uncataloged source within the WXT localization region
\citep{GCN42377} (see Fig.~\ref{fig:image}).
We determined the X-ray position with an unbinned maximum-likelihood fit of the calibrated point-spread function plus a uniform background to the 0.3--10~keV events of FXT-A and FXT-B in the first observation, obtaining $(\mathrm{R.A.},\mathrm{Dec.})=(306.7452^\circ,-38.3045^\circ)$ (J2000).
The 90\% uncertainty of $9^{\prime\prime}$ is dominated by the systematic uncertainty of FXT positions \cite{Yuan2022}.
We analyzed the three epochs with detections, summarized
in Table~I of the main text.
The data were reduced with \texttt{fxtsoft} v1.30 and
CALDB v1.30, applying the standard screening criteria
and retaining events with grades 0--12.
Source photons were extracted from a circular region
of radius $50^{\prime\prime}$, with the background
measured in a nearby source-free circle of radius
$150^{\prime\prime}$.
Ancillary responses and redistribution matrices were
generated for the individual spectra. Both FXT-A and FXT-B spectra were used for the first two epochs, whereas only an FXT-B spectrum was available for the third epoch.

\subsection{Gamma-ray observations}
EP251021b was within the field of view of the
\textit{Fermi} Gamma-ray Burst Monitor (GBM),
but did not produce an on-board trigger.
A temporally and spatially consistent signal was subsequently
identified by the GBM targeted search \citep{GCN42379}.
We retrieved the continuous time-tagged event (TTE) data
covering the burst and background intervals from the public
\textit{Fermi}/GBM archive \footnote{\url{https://heasarc.gsfc.nasa.gov/FTP/fermi/data/gbm/daily/}}.
We analyzed data from NaI detectors n6, n7 and n8,
whose boresights were closest to the source direction
among the NaI detectors.

For each detector and energy channel, we modeled the background count
rate with a first-order polynomial fitted over $T_0+[-20,-5]$~s and
$T_0+[75,200]$~s. We averaged the fitted rates over the spectral extraction
interval and converted them to expected background counts using the
effective exposure of the source spectrum. We generated the detector
response matrices for the source position using the spacecraft attitude
at the start of that interval.


\subsection{Optical observations}
\subsubsection{Optical imaging}
The 0.7-m Thai Robotic Telescope at Cerro Tololo (TRT-CTO) observed the field in the $r$ band with a total 300 s exposure starting on 2025 October 22 at 00:29:00 UTC (mid-time $T_0+0.419$ d), and detected the optical counterpart within the FXT error circle.

Unfiltered imaging with the 0.6-m BOOTES-7 telescope \citep{Castro-Tirado2023_obs, Hu2023_obs} (San Pedro de Atacama, Chile) at a mid-time of 2025 October 22, 04:07:57 UTC ($T_0 + 0.569$~d) reached a $3\sigma$ depth of 20.1~mag (AB) without detecting the counterpart.

\textit{SVOM}/VT observations began on 2025 October 22 at 20:09:33 UTC and lasted for two orbits, with simultaneous imaging in the VT$_B$ and VT$_R$ channels, covering approximately 400--650 and 650--1,000 nm, respectively.
The counterpart was recovered in the stacked images of both channels ($53 \times 70$~s and $51 \times 70$~s, respectively), at a mean epoch of $\approx T_0+30.8$~h.

VST/OmegaCAM imaged the field in the $r$ band on 2025 October 23 between 00:31 and 01:01~UTC 
(mid-time $T_0+1.43$~d; $6\times300$~s exposures, two of which placed the transient in a CCD gap, so that the remaining four give a total of 1,200~s; seeing $0.7''$). The frames were reduced with the ESO OmegaCAM pipeline (v1.2.5) run through EsoRex \citep{esorex}, and the four frames covering the transient were co-added with SWarp \citep{swarp}.

Late-time imaging of the field was obtained with VLT/FORS2 in the $R_{\rm SPECIAL}$ filter on 2026 June 15 ($T_0+237$ d; $900$~s exposure; seeing $0.7''$; airmass 1.05). The frames were reduced with the ESO Reflex FORS2 imaging pipeline \citep{esoreflex}.

The astrometric solutions of the TRT-CTO, \textit{SVOM}/VT, OmegaCAM, and FORS2 images
were tied to \textit{Gaia} DR3 \citep{GaiaCollaboration2023}. The counterpart position was measured from the VST/OmegaCAM image, in which it is detected at the highest significance, giving $\mathrm{R.A.} = 20^{\mathrm{h}}26^{\mathrm{m}}58.820^{\mathrm{s}}$, $\mathrm{Dec.} = -38^{\circ}18'13.00''$ (J2000) with a $1\sigma$ uncertainty of $0.1''$, consistent with the positions measured in the TRT-CTO and \textit{SVOM}/VT images.

We performed point-spread-function (PSF) photometry and calibrated the zero points against point sources in the Legacy Survey DR11 catalog \citep{LS}. For VST/OmegaCAM $r$, the catalog $r$ magnitudes were used directly. For FORS2 $R_{\rm SPECIAL}$, the catalog magnitudes were converted to Cousins $R$ with the Lupton (2005) transformation \footnote{\url{https://www.sdss4.org/dr17/algorithms/sdssUBVRITransform/}} and then to the AB system. For \textit{SVOM}/VT, the catalog magnitudes were converted to the VT system with the synthetic transformations of \cite{Yao2026}. The derived magnitudes are reported in Table~\ref{tab:optical}. Prior to modeling, we corrected them for Galactic extinction, adopting $E(B-V) = 0.0476$~mag from the recalibrated dust maps \citep{Schlegel1998,Schlafly2011} and the extinction law of \citet{Cardelli1989} with $R_V = 3.1$.  No correction for host-galaxy extinction was applied.

\subsubsection{Optical spectroscopy}\label{sec:xsh}
The candidate host G1 was observed with VLT/X-shooter on 2026 August 8, with $4 \times 600$~s exposures in each of the UVB, VIS and NIR arms. The telescope was nodded along the $1.0''\times 11''$ slit, oriented at a position angle of $40^\circ$ east of north (seeing $0.6''$, airmass 1.0). The data were reduced with the ESO Reflex X-shooter pipeline. 
The extracted one-dimensional spectrum is shown in Fig.~3c of the main text, and zooms on the lines in Fig.~\ref{fig:g1lines}.

\begin{table}[t]
\caption{Optical and near-infrared photometry of EP251021b and of the candidate host galaxy G1.
Times are mid-exposure epochs relative to $T_0$.
Magnitudes are in the AB system and not corrected for Galactic extinction.
Upper limits are $3\sigma$ if not otherwise specified.}
\label{tab:optical}
\begin{threeparttable}
\begin{ruledtabular}
\begin{tabular}{lccc}
$\Delta t$ (d) & Telescope/Instrument & Filter & Magnitude \\
\hline
\multicolumn{4}{l}{\textbf{\textit{Afterglow}}} \\
0.4 & TRT-CTO      & $r$               & $21.9\pm0.1$ \\
0.6 & BOOTES-7     & clear             & $>20.1$ \\
1.3 & \textit{SVOM}/VT      & VT$_B$            & $23.4\pm0.3$ \\
1.3 & \textit{SVOM}/VT      & VT$_R$            & $22.7\pm0.2$ \\
1.4 & VST/OmegaCAM & $r$               & $23.3\pm0.1$ \\
237 & VLT/FORS2    & $R_{\rm SPECIAL}$ & $>26.8$ \\
\hline
\multicolumn{4}{l}{\textbf{\textit{Candidate host galaxy G1}}} \\
-- & \textit{GALEX} & $FUV$ & $23.1\pm0.6$\tnote{a} \\
-- & \textit{GALEX} & $NUV$ & $22.99\pm0.43$\tnote{a} \\
-- & LS & $g$ & $21.03\pm0.01$\tnote{b} \\
-- & LS & $r$ & $20.37\pm0.01$\tnote{b} \\
-- & LS & $i$ & $20.07\pm0.02$\tnote{b} \\
-- & LS & $z$ & $19.94\pm0.03$\tnote{b} \\
-- & VISTA & $Y$ & $20.03\pm0.16$\tnote{c} \\
-- & VISTA & $J$ & $19.55\pm0.15$\tnote{c}\\
-- & VISTA & $K_{\rm s}$ & $19.55\pm0.36$\tnote{c} \\
-- & \textit{WISE} & $W1$ & $20.20\pm0.08$\tnote{d} \\
-- & \textit{WISE} & $W2$ & $20.54\pm0.19$\tnote{d} \\
\end{tabular}
\end{ruledtabular}
\begin{tablenotes}
\footnotesize
\item[a] \textit{GALEX} All-sky Imaging Survey catalog \citep{Martin2005,Morrissey2007}. The $FUV$ magnitude is from forced photometry on the image.
\item[b] Legacy Survey DR11 \citep{LS}.
\item[c] VISTA VHS catalog \citep{McMahon2013}, $5.7''$ aperture, converted to the AB system. The $K_{\rm s}$ magnitude is from forced photometry on the image.
\item[d] CatWISE2020 catalog \citep{Marocco2021}, converted to the AB system.
\end{tablenotes}
\end{threeparttable}
\end{table}

\par\smallskip
\subsection{Radio observations}
We observed EP251021b with the Australia Telescope Compact Array
(ATCA; project C3735) on 2025 December 30, approximately 69.5 days
after the X-ray trigger. The data were calibrated and reduced using
the Common Astronomy Software Applications (CASA) package. Only five
antennas (CA01--CA05) were included in the analysis.
PKS 1934$-$638 was used as the primary flux-density and bandpass
calibrator, while PKS 2002$-$375 served as the complex-gain calibrator.
The absolute flux-density scale was established using the
Perley--Butler (2010) model. Bandpass, complex-gain, and instrumental
polarization-leakage calibrations were performed, and the resulting
solutions were applied to the target.

The calibrated visibilities were imaged in Stokes I using the CASA
\texttt{tclean} task with multi-frequency synthesis, Briggs weighting
(robust = 0.5), and H\"ogbom CLEAN deconvolution. The resulting image
has an effective reference frequency of 8.4 GHz and a synthesized
beam of $11.0^{\prime\prime} \times 1.8^{\prime\prime}$
(position angle $-2.5^\circ$). No significant radio emission was
detected at the transient position. The image reaches a local rms
noise of approximately $10\,\mu\mathrm{Jy\,beam^{-1}}$,
corresponding to a $3\sigma$ flux-density upper limit of
$30\,\mu\mathrm{Jy}$ at approximately 8.4 GHz.

\section{Prompt emission}\label{sec:prompt}
\subsection{Temporal analysis}
\subsubsection{X-ray duration}
We measured the WXT duration from the 0.5--4 keV source
and background light curves binned at 1 s.
The burst interval, $T_0$ to $T_0+26$ s, was selected
by examining the Bayesian-block representation of the
light curve and the source excess above the local background.
Within this interval, we accumulated the background-subtracted
counts and determined the times at which the cumulative
distribution reached 5\% and 95\% of the total,
yielding $t_{05,X}=T_0+1.2$ s and
$t_{95,X}=T_0+24.9$ s.
The uncertainty in the duration was estimated by independently
Poisson-resampling the source and background counts,
repeating the calculation for each realization,
and taking the standard deviation of the resulting durations.
We obtain
\begin{equation}
T_{90,X}=t_{95,X}-t_{05,X}=23.7\pm1.6~{\rm s}.
\end{equation}
We compared $T_{90,X}$ with the duration distributions
of other extragalactic fast X-ray transients by digitizing
the published histograms \citep{Wu2026}.
The reconstructed distributions comprise 35 events with
reported gamma-ray burst (GRB) associations and 70 without,
as shown in Fig.~2a of the main text.

\subsubsection{Gamma-ray pulse profile and duration}
We constructed the 8--900 keV GBM light curves on a common 1.024 s grid, estimating the background for each detector before combining the light curves. The light curve is dominated by a single pulse whose weak tail makes a duration derived from cumulative net counts sensitive to background fluctuations. We therefore estimated the duration by fitting the pulse with the Norris profile \citep{Norris2005},
\begin{equation}
I(t)=A\exp\left[
2\sqrt{\frac{\tau_1}{\tau_2}}
-\frac{\tau_1}{t-t_s}
-\frac{t-t_s}{\tau_2}
\right],
t>t_s,
\label{eq:methods_norris}
\end{equation}
with $I(t)=0$ for $t\leq t_s$. Here $t$ is measured relative to $T_0$, $A$ is the peak count rate, $t_s$ is the onset parameter, and $\tau_1$ and $\tau_2$ describe the pulse rise and decay. The model was integrated over each time bin, accounting for the live-exposure fraction, and fitted to the observed counts together with the estimated background over $T_0+[-5,75]$ s using a Poisson likelihood. The best-fitting single pulse has $t_s=-2.3$ s, $\tau_1=2.1$ s and $\tau_2=1.7$ s.

The gamma-ray duration was determined from the 5\% and 95\% points of the integrated pulse profile. The best-fitting profile gives $t_{05,\gamma}=T_0-1.3$ s and $t_{95,\gamma}=T_0+4.9$ s, corresponding to a duration of $6.2$ s. We estimated the uncertainty in $T_{90}$ by repeating the fit on simulated light curves that include Poisson counting noise and background uncertainties. Each realization was refitted and its duration recalculated. We obtain
\begin{equation}
T_{90,\gamma}=6.2^{+1.7}_{-1.2}~{\rm s},
\end{equation}
where the uncertainties are estimated from the 16th and 84th percentiles of the resampled durations.

\subsubsection{Spectral lag}
We measured the spectral lag between the 15--25 and
25--100 keV GBM light curves using the cross-correlation
method \citep{Band1997}.
After subtracting the background separately for each
detector and energy band, we combined the light curves
from detectors n6, n7 and n8.
The normalized cross-correlation function was calculated
over $T_0+[-5,5]$ s with 0.5 s bins.
Its peak was located by fitting a Gaussian plus a constant.
We adopt the convention that positive lags indicate
a delay of the softer emission.
The uncertainty was estimated by independently
Poisson-resampling the counts in each detector and
energy band, refitting the backgrounds, and taking
the standard deviation of the resulting lags.
We obtain
\begin{equation}
\tau_{\rm lag}=0.2\pm0.3~{\rm s},
\end{equation}
consistent with zero.
Repeating the analysis with 64, 128 and 256 ms bins
also yielded lags consistent with zero.

\subsubsection{Minimum variability timescale}
We searched for the minimum variability timescale
in the combined 8--900 keV GBM light curve over the
single-pulse interval using the variance-ratio method
\citep{Bhat2013}.
We compared count fluctuations in the burst and background
intervals at different time resolutions, searching for
a turnover in the variance ratio per unit bin width
that marks the transition from counting noise to
intrinsic variability. However, no clear turnover was resolved, and the minimum
variability timescale could not be reliably determined.

\begin{figure*}[t]
    \centering
    \begin{overpic}[width=0.70\textwidth]{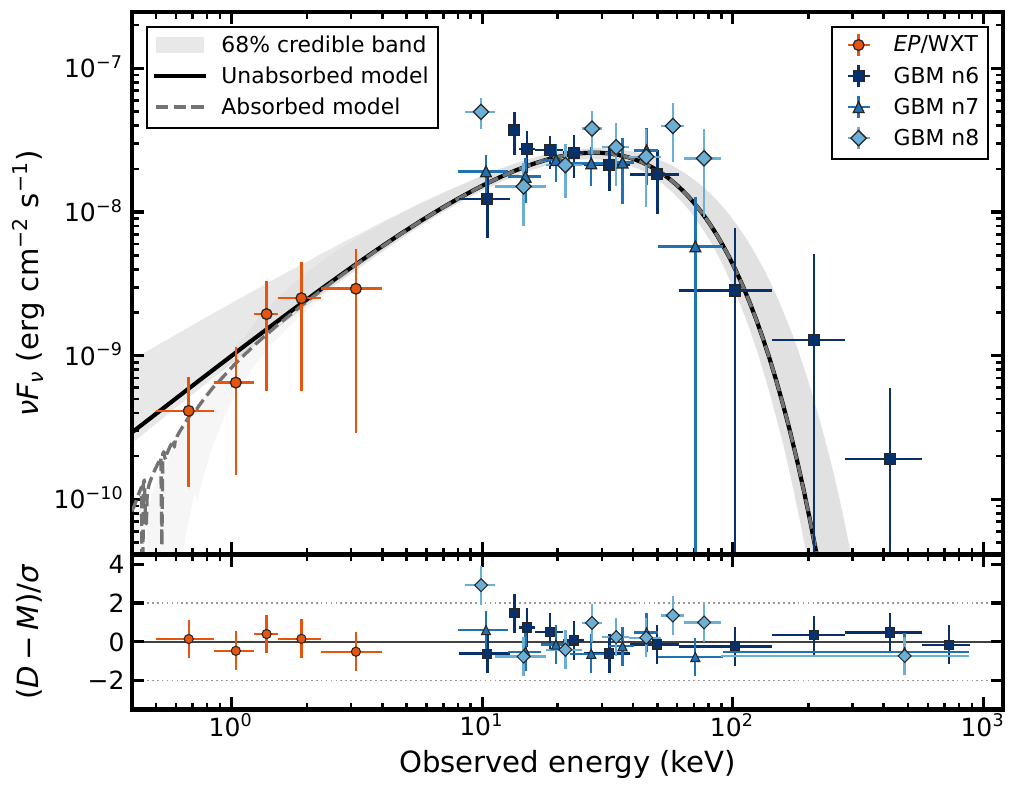}
    \end{overpic}
    \caption{\textbf{Time-integrated WXT--GBM spectrum of EP251021b over $T_{90,\gamma}$.} \textbf{Upper:} Simultaneous WXT (0.5--4\,keV) and \textit{Fermi}/GBM NaI (8--900\,keV) spectra, unfolded with the best-fitting absorbed cutoff power-law model. Solid and dashed curves show the unabsorbed and absorbed models, with shading marking the pointwise 68\% posterior credible intervals. Error bars are $1\sigma$. \textbf{Lower:} Residuals $(D-M)/\sigma$, where $D$ is the background-subtracted count spectrum, $M$ the response-folded model and $\sigma$ the statistical uncertainty of $D$ including the background.}
    \label{fig:wxt_gbm_cpl_spectrum}
\end{figure*}

\subsection{Spectral analysis}
We fitted the count spectra with response-folded models using
\texttt{BaySpec} \footnote{\url{https://github.com/jyangch/bayspec}},
sampling the posterior distributions with \texttt{MultiNest}
\citep{Feroz2009}.
Galactic and intrinsic absorption were modeled with \texttt{TBabs} and \texttt{zTBabs}, respectively, with the elemental abundances of \citet{Wilms2000} and the photoionization cross-sections implemented in these models.
The Galactic hydrogen column density was fixed at $N_{\rm H,Gal}=4.51\times10^{20}\,{\rm cm^{-2}}$ \citep{Willingale2013}, and the intrinsic absorber was placed at $z=0.19604$. Unless otherwise stated, spectral parameters and derived quantities are given as posterior medians with 16th--84th percentile uncertainties.

\subsubsection{Soft X-ray spectrum}
The WXT spectrum was extracted over the $T_{90,X}$ interval and fitted in the 0.5--4 keV band. We grouped the spectrum to at least one source count per bin and used the Poisson source-and-background statistic implemented as \texttt{cstat} in \texttt{BaySpec}.

We considered absorbed power-law (PL) and blackbody (BB) models. Their unabsorbed photon spectra are
\begin{align}
N_{\rm PL}(E) &= A\left(\frac{E}{E_*}\right)^{-\Gamma_{\rm l}},
\label{eq:methods_pl}\\
N_{\rm BB}(E) &= K_{\rm BB}\frac{E^2}{\exp(E/kT)-1}.
\label{eq:methods_bb}
\end{align}
Here $E$ is the observer-frame photon energy, $E_*=100\,{\rm keV}$, and $A$ and $K_{\rm BB}$ are normalization constants. The parameter $kT$ is the blackbody temperature and $\Gamma_{\rm l}$ is the photon index. The conventional X-ray PL photon index is $\Gamma_X=\Gamma_{\rm l}$. We compared models fitted to the same data using the Bayesian information criterion (BIC) \citep{Schwarz1978}.

The WXT fitting results are summarized in Table~I of the main text. The PL model has the lowest BIC and gives $\Gamma_X=2.4^{+0.7}_{-0.6}$. The BIC difference between the PL and BB models ($\Delta{\rm BIC}=3.9$) does not conclusively distinguish between thermal and non-thermal interpretations of the soft X-ray emission.

We used the PL fit to convert the WXT count-rate light curve to unabsorbed
flux. The time-averaged 0.5--4~keV flux was
$(3.8^{+1.6}_{-0.8})\times10^{-9}\,\mathrm{erg\,cm^{-2}\,s^{-1}}$.
We extrapolated the PL spectrum to estimate fluxes in broader X-ray bands.
To propagate the spectral-fit uncertainties, we recomputed the unabsorbed
flux in each band for each posterior sample.

\subsubsection{Joint X-ray and gamma-ray spectral fitting}
To constrain the prompt spectrum over a broader energy range, we jointly fitted the simultaneous WXT and GBM spectra extracted over the $T_{90,\gamma}$ interval. We used WXT data at 0.5--4 keV and GBM data from detectors n6, n7 and n8 at 8--900 keV, grouping the spectra to at least two source counts per bin. A common absorbed continuum was fitted to all four spectra. The GBM normalization factors were fixed to unity, while a multiplicative factor $C_{\rm WXT}$ was allowed to vary to account for relative calibration uncertainty.

We considered BB, cutoff power-law (CPL), and Band models. The CPL and Band spectra are
\begin{align}
N_{\rm CPL}(E) &= A\left(\frac{E}{E_*}\right)^{-\Gamma_{\rm l}}
\exp\left(-\frac{E}{E_{\rm c}}\right),
\label{eq:methods_cpl}\\
N_{\rm Band}(E) &=
\begin{cases}
A\left(\frac{E}{E_*}\right)^{-\Gamma_{\rm l}}
e^{-E/E_{\rm c}},
& E\leq E_{\rm b},\\[6pt]
A\left(\frac{E_{\rm b}}{E_*}\right)^{\Gamma_{\rm h}-\Gamma_{\rm l}}
e^{\Gamma_{\rm l}-\Gamma_{\rm h}}
\left(\frac{E}{E_*}\right)^{-\Gamma_{\rm h}},
& E>E_{\rm b}.
\end{cases}
\label{eq:methods_band}
\end{align}
Here $\Gamma_{\rm l}$ and $\Gamma_{\rm h}$ are the low- and high-energy photon indices, and $E_{\rm c}$ is the exponential cutoff energy. The Band break occurs at $E_{\rm b}=(\Gamma_{\rm h}-\Gamma_{\rm l})E_{\rm c}$. For the CPL model with $\Gamma_{\rm l}<2$, and the Band model with $\Gamma_{\rm l}<2$ and $\Gamma_{\rm h}>2$, the $\nu F_\nu$ peak lies at $E_{\rm p}=(2-\Gamma_{\rm l})E_{\rm c}$.

We used \texttt{cstat} for WXT, treating both source and background counts as Poisson-distributed. For GBM, we used \texttt{pgstat} to account for Poisson source counts and Gaussian uncertainties in the fitted background. The total statistic, denoted ${\rm STAT}$, is the sum of the contributions from the individual spectra.

The joint fitting results are summarized in Table~I of the main text. The CPL fit gives ${\rm STAT}/{\rm dof}=75.8/118$, $\Gamma_{\rm l}=0.8^{+0.2}_{-0.2}$, $E_{\rm c}=23.2^{+7.2}_{-4.7}$ keV and $E_{\rm p}=28.3^{+4.2}_{-3.6}$ keV, with $C_{\rm WXT}=1.0^{+0.1}_{-0.1}$. The CPL fit is shown in Fig.~\ref{fig:wxt_gbm_cpl_spectrum}. The Band model gives a consistent peak energy but leaves the high-energy index weakly constrained. Its BIC exceeds that of the CPL model by 4.8, favoring the CPL description.


\subsection{Prompt-emission energetics}
We calculated the prompt energetics at $z=0.19604$.
For each joint WXT--GBM CPL posterior sample,
we integrated the unabsorbed energy spectrum over
$1/(1+z)$--$10^4/(1+z)$ keV in the observer frame,
corresponding to 1--$10^4$ keV in the source rest frame,
to obtain the bolometric flux $F_{\rm bol}$.
The isotropic-equivalent radiated energy and
rest-frame spectral peak are
\begin{equation}
\begin{aligned}
E_{\gamma,\rm iso}
&=\frac{4\pi d_L^2F_{\rm bol}\Delta t_{\rm obs}}{1+z},\\
E_{\mathrm{p},z}&=(1+z)(2-\Gamma_{\rm l})E_{\rm c},
\end{aligned}
\label{eq:methods_energetics}
\end{equation}
where $d_L$ is the luminosity distance and $\Delta t_{\rm obs}=6.2$~s is the observer-frame spectral integration time.

The posterior gives
$F_{\rm bol}=(6.2^{+0.7}_{-0.6})\times10^{-8}\,
{\rm erg\,cm^{-2}\,s^{-1}}$,
\begin{equation}
\begin{aligned}
E_{\gamma,\rm iso}
&=(3.8^{+0.4}_{-0.3})\times10^{49}\,{\rm erg},\\
E_{\mathrm{p},z}&=33.9^{+5.0}_{-4.3}\,{\rm keV}.
\end{aligned}
\end{equation}
The time-averaged isotropic-equivalent luminosity is
$L_{\gamma,\rm iso}=
(7.2^{+0.8}_{-0.7})\times10^{48}\,
{\rm erg\,s^{-1}}$.

We estimated the peak luminosity by scaling the
time-averaged bolometric flux by the ratio of the
brightest observer-frame mean count rate to the
mean count rate over the spectral interval,
\begin{equation}
L_{\gamma,\rm p}
=4\pi d_L^2F_{\rm bol}
\frac{\langle I\rangle_{\rm peak,1s}}
     {\langle I\rangle_{\rm spec}}.
\end{equation}
The ratio was calculated from the Norris pulse model. Combining resampled pulse fits with independent draws from
the spectral posterior gives
$L_{\gamma,\rm p}=(1.4^{+0.2}_{-0.2})\times10^{49}\,
{\rm erg\,s^{-1}}$.


\begin{figure*}
    \centering
    \includegraphics[width=1\linewidth]{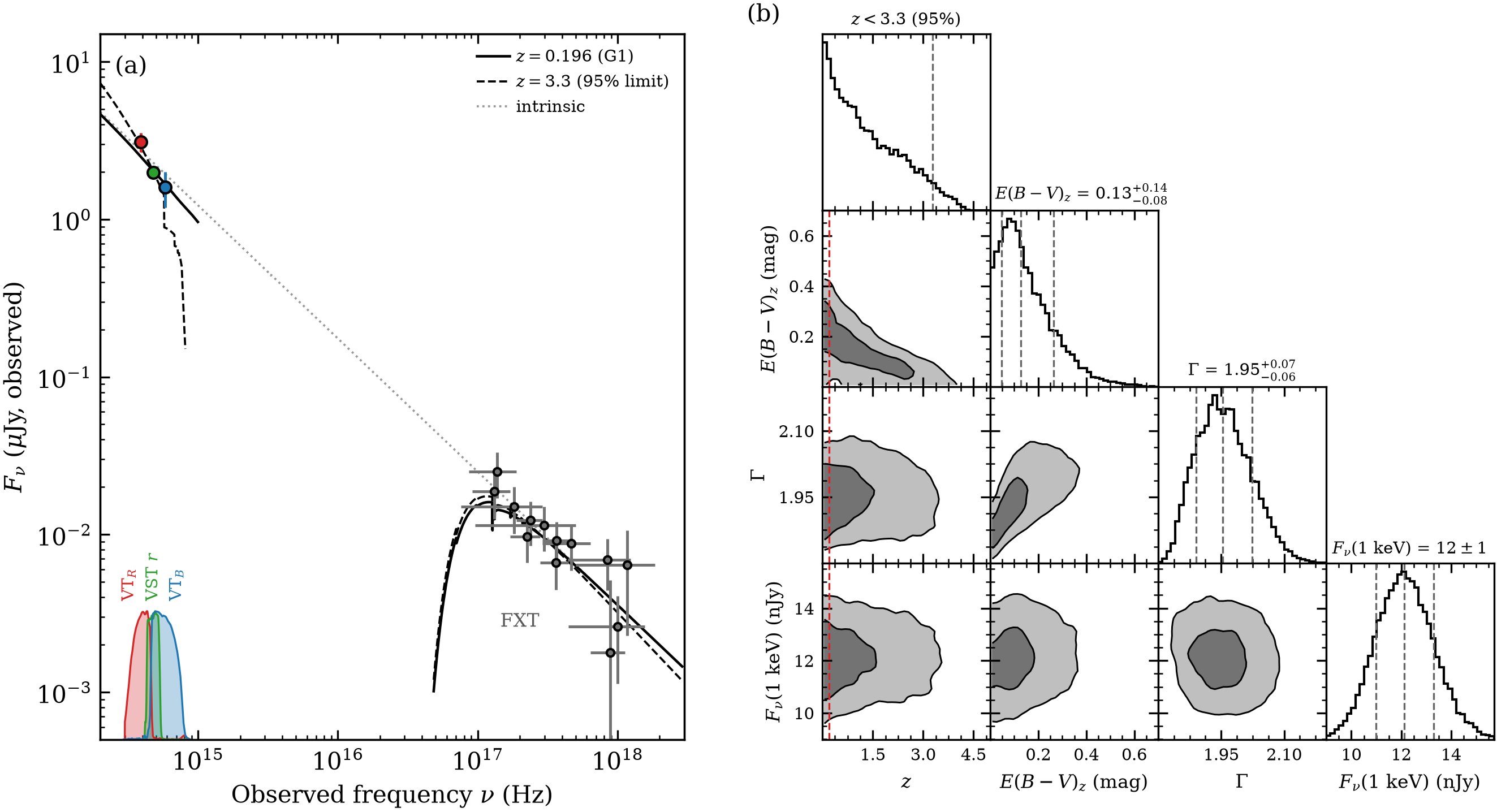}
    \caption{\textbf{Broadband spectral energy distribution of EP251021b at 1.3~d from the joint fit of the optical photometry and the FXT spectra.}
    The model is a single power law attenuated by Galactic extinction and absorption, Small Magellanic Cloud (SMC)-type dust at the redshift of the burst and the intergalactic medium \citep{Meiksin2006}, fitted jointly to the optical photometry and the FXT spectra. \textbf{(a)} FXT spectra of both epochs (gray), unfolded through the best-fit model, rebinned for display and scaled to 1.3~d as $t^{-1.5}$, and the optical photometry (VT$_B$ blue, VST $r$ green, VT$_R$ red; not corrected for extinction), with the VST $r$ flux scaled to the VT epoch. The solid line is the best fit at the redshift of G1 ($z = 0.19604$) without intrinsic extinction ($\Gamma = 1.85$), and the dotted gray line the same model without absorption or extinction. The dashed line is the best fit with the redshift fixed at the 95\% upper limit, $z = 3.3$, and the extinction free. Filter response curves of the three bands are drawn along the bottom.
    \textbf{(b)} Posterior distributions of $z$, $E(B-V)_z$, $\Gamma$ and $F_\nu(1\,{\rm keV})$ from the joint fit with the redshift free. Contours enclose 68\% and 95\% of the posterior. The gray dashed line in the $z$ panel marks the 95\% upper limit, $z<3.3$, and the red dashed lines mark the redshift of G1.
    }
    \label{fig:agsed}
\end{figure*}

\section{Afterglow}\label{sec:afterglow}
\subsection{X-ray spectra and light curve}\label{sec:fxt}
The 0.3--10 keV FXT spectra from the three detected epochs were jointly fitted with an absorbed PL model. The spectra were grouped to at least one source count per bin and fitted using the Poisson source-and-background statistic. The intrinsic column density and photon index were tied across epochs, while the normalization was allowed to vary between epochs. Within each epoch, the FXT-A and FXT-B spectra shared the same model parameters. We tied the photon index across epochs because the indices obtained when allowed to vary independently are consistent within their 68\% credible intervals, and the model with independent indices is disfavored by the BIC ($\Delta{\rm BIC}=6.3$).

The joint FXT fit gives $C/{\rm dof}=157.6/133$. The common photon index, shared intrinsic column density and unabsorbed 0.3--10 keV fluxes are listed in Table~I of the main text. Fluxes and their uncertainties were calculated by integrating the unabsorbed model for each joint posterior sample.


We modeled the unabsorbed 0.3--10~keV FXT fluxes from the joint
spectral fit with a power-law decay,
\begin{equation}
F_X(t)=F_{X,1\,\mathrm{d}}
\left(\frac{t}{1\,\mathrm{d}}\right)^{-\alpha_t}.
\end{equation}
For each observation, we averaged the model flux over the good-time
intervals. We fitted the median fluxes in log space using the covariance
matrix estimated from the joint spectral posterior. The fit gives
$\alpha_t=1.5^{+0.2}_{-0.2}$ and
$F_{X,1\,\mathrm{d}}=1.6\times10^{-13}\,\mathrm{erg\,cm^{-2}\,s^{-1}}$.


For the two late FXT non-detections, we combined the FXT-A/B data and derived a single one-sided $3\sigma$ Bayesian Poisson upper limit from the source and scaled background counts. The count limit was converted to an unabsorbed 0.3--10~keV flux using the individual ancillary response files (ARFs) and redistribution matrix files (RMFs), assuming an absorbed power-law spectrum with $\Gamma_X=2.4$ and $N_{\rm H,z}=0.8\times10^{21}\,{\rm cm^{-2}}$, as inferred from the joint FXT fit. The resulting upper limit is $F_X<2.8\times10^{-14}\,{\rm erg\,cm^{-2}\,s^{-1}}$.


\subsection{Optical-to-X-ray spectral energy distribution}\label{sec:agsed}
We modeled the optical-to-X-ray spectral energy distribution at the epoch of the \textit{SVOM}/VT observation by fitting the optical photometry and the FXT spectra simultaneously in \texttt{XSPEC}.
The optical data (Table~\ref{tab:optical}, the \textit{SVOM}/VT magnitudes and the VST/OmegaCAM $r$ magnitude obtained $3.5$~h later and scaled to the VT epoch with the decay measured in the $r$ band, $F_\nu \propto t^{-1.04 \pm 0.12}$) were converted into a three-channel spectrum whose response matrix contains the measured filter response curves.
The X-ray data are the FXT-A and FXT-B spectra of the first two epochs ($0.61$ and $1.57$~d), fitted in the $0.3$--$10$~keV band and scaled to the optical epoch with the power-law decay of the FXT light curve ($\alpha_t = 1.5$; Sec.~\ref{sec:fxt}).
We used the $\chi^2$ statistic for the optical points and the $C$ statistic for the X-ray spectra.

The model is a single power law from the optical to the X-rays, with photon index $\Gamma$.
It is attenuated by Galactic extinction ($E(B-V) = 0.0476$~mag) and Galactic photoelectric absorption ($N_{\rm H,Gal} = 4.51 \times 10^{20}$~cm$^{-2}$), both fixed, by dust along the line of sight at the redshift of the burst, with an SMC extinction curve \citep{Pei1992} and color excess $E(B-V)_z$, and by the intergalactic medium \citep{Meiksin2006} (\texttt{redden*TBabs*zdust*zigm*powerlaw}).
This intrinsic extinction and the intergalactic absorption share a single redshift, which we varied to constrain the distance of the burst.
Intrinsic photoelectric absorption was ignored, as adding it changes the fit statistic by less than $0.3$.

We first fixed the redshift at that of G1 ($z = 0.19604$). At $23.3$~kpc from G1 the line of sight is expected to be nearly free of dust, and the data agree with this: a fit without intrinsic extinction gives $\Gamma = 1.85 \pm 0.02$ (statistic $122.6$ for 120 dof; black solid line in Fig.~\ref{fig:agsed}a), and leaving the extinction free yields $E(B-V)_z = 0.23^{+0.16}_{-0.17}$~mag, an improvement that is not significant ($\Delta{\rm BIC} = 3.1$ in favor of no extinction). Such an extinction would exceed by more than an order of magnitude the reddening measured in the halos of galaxies at this projected distance \citep{Menard2010}, but the value is consistent with zero at the $1.3\sigma$ level. We therefore adopted the model without intrinsic extinction.
We then let the redshift vary, together with $E(B-V)_z$, $\Gamma$ and the normalization. 
The posterior distribution of the parameters is shown in Fig.~\ref{fig:agsed}b.
At higher redshift the Lyman-$\alpha$ forest, which enters the VT$_B$ band at $z\simeq2.3$, and the Lyman limit, which reaches its blue edge at $z\simeq3.4$, would suppress the VT$_B$ flux below the measured value, while the VT$_R$ band and the X-rays are unaffected. 
Marginalizing over the other parameters, we obtain $z < 3.3$ at the 95\% confidence level.

\subsection{Afterglow modeling}\label{sec:ag_corner}
\begin{figure}[htbp]
    \centering
    \includegraphics[width=\columnwidth]{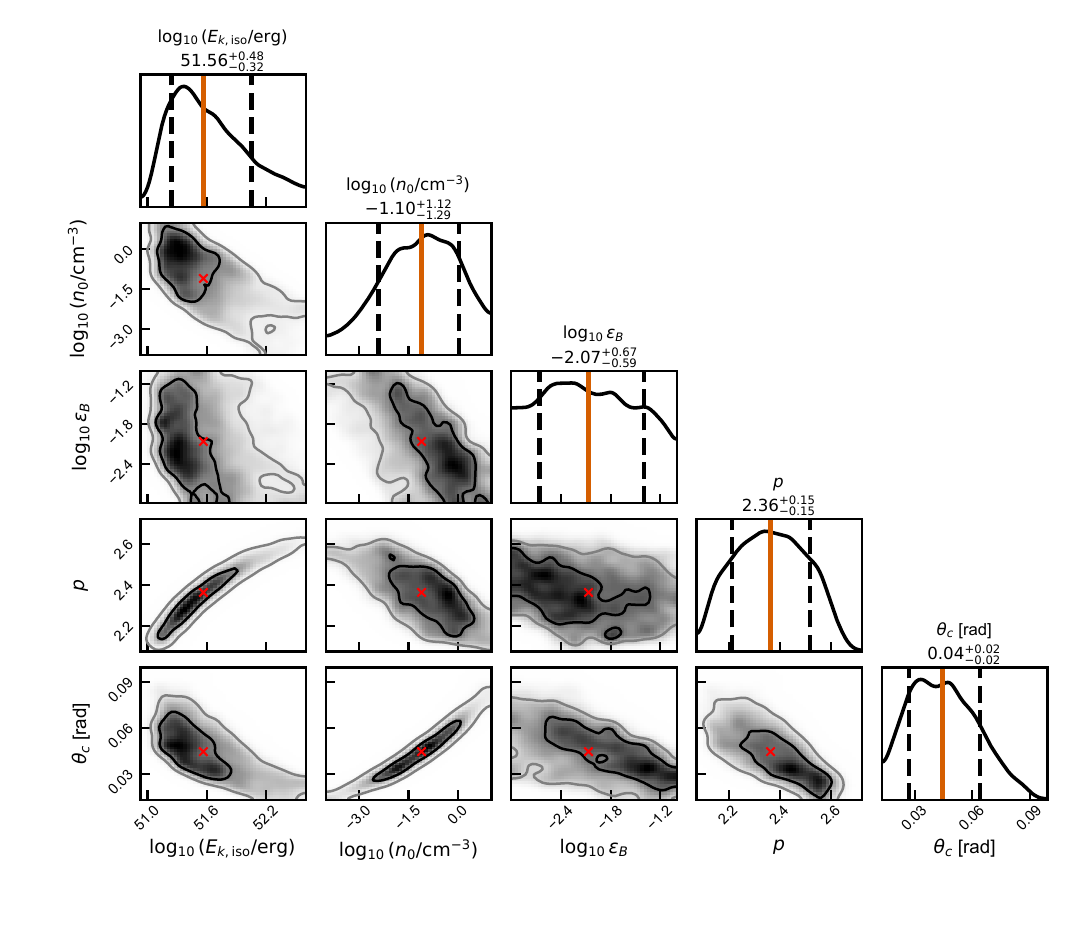}
    \caption{\textbf{Afterglow parameter distributions.} Marginal distributions and correlations of the five free parameters of the Gaussian structured-jet model, assuming $q=\theta_{\rm obs}/\theta_c=2$. Black dashed lines mark the 16th and 84th percentiles, while orange solid lines mark the posterior medians; contours enclose 39.3\% and 86.5\% of the sampled posterior probability.}
    \label{fig:afterglow_corner}
\end{figure}

For the broadband afterglow fit described in the End Matter of the main text, we ran \texttt{emcee} with 12 walkers, discarding 2,000 burn-in steps and retaining 5,000 production steps. The resulting marginal posterior distributions are shown in Fig.~\ref{fig:afterglow_corner}.

\section{Host galaxy association}\label{sec:host}


\subsection{Candidate host galaxy G1}\label{sec:host_g1}
\subsubsection{Morphology}\label{g1_morph}
We modeled the FORS2 image of G1 with \texttt{GALFIT} \citep{Peng2010}. The model consists of a S\'ersic disk and a Gaussian component $1.3''$ west of the center, which accounts for a compact clump in the image. The disk has $r_{\rm e} = 0.96''$ ($3.2$~kpc), $n = 1.27$, $b/a = 0.32$ and position angle $= 66^\circ$, and the clump holds 12\% of the light. The
half-light semi-major axis of the two components together is $1.07''$ ($3.6$~kpc), which we adopt as the size
of G1. The near-exponential profile and the axis ratio indicate a disk galaxy seen at $i \simeq 74^\circ$.


\begin{figure*}
    \includegraphics[width=\textwidth]{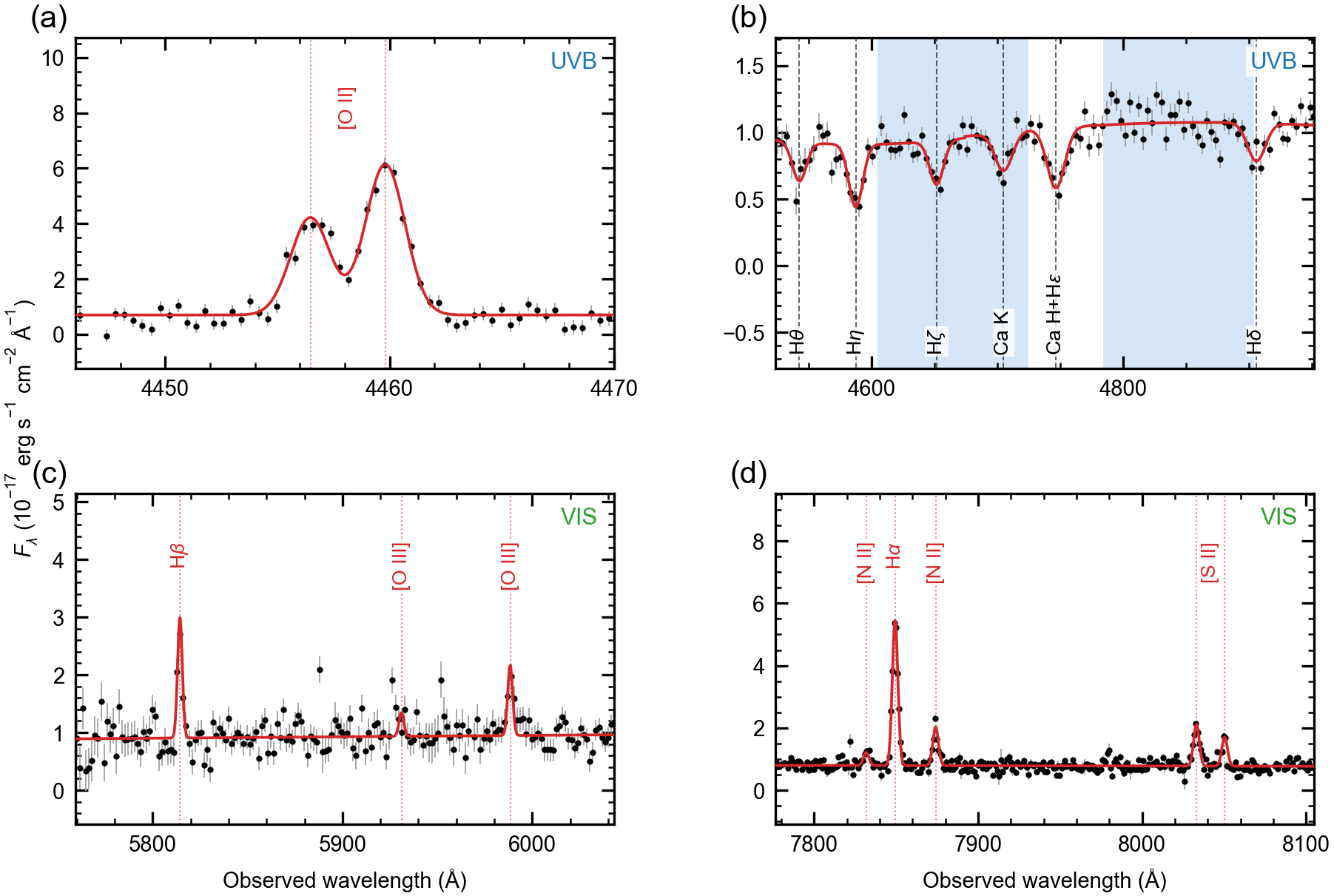}
    \caption{\textbf{Emission and absorption lines of G1.}
    Sections of the X-shooter spectrum (points with $1\sigma$ errors) with the line fits at $z = 0.19604 \pm 0.00004$ (red curves). 
    \textbf{(a)} The [O\,\textsc{ii}] $\lambda\lambda 3726, 3729$ doublet.
    \textbf{(b)} Stellar absorption lines, the high-order Balmer lines H$\theta$, H$\eta$ and H$\zeta$, Ca\,\textsc{ii}~K, Ca\,\textsc{ii}~H blended with H$\epsilon$, and H$\delta$. The light blue bands mark the bandpasses of the $D_n(4000)$ index.
    \textbf{(c)} H$\beta$ and [O\,\textsc{iii}] $\lambda\lambda 4959, 5007$.
    \textbf{(d)} H$\alpha$, [N\,\textsc{ii}] $\lambda\lambda 6548, 6583$ and [S\,\textsc{ii}] $\lambda\lambda 6716, 6731$.}  
    \label{fig:g1lines}
\end{figure*}

\subsubsection{Spectroscopic redshift and line diagnostics}\label{sec:g1_spec}
We fitted the emission lines of the one-dimensional spectrum (Sec.~\ref{sec:xsh}), [O\,\textsc{ii}] $\lambda\lambda 3726, 3729$, H$\gamma$, H$\beta$, [O\,\textsc{iii}] $\lambda\lambda 4959, 5007$, H$\alpha$, [N\,\textsc{ii}] $\lambda\lambda 6548, 6583$ and [S\,\textsc{ii}] $\lambda\lambda 6716, 6731$, with Gaussian profiles sharing one redshift and one velocity dispersion per spectrograph arm, on a local linear continuum. The [N\,\textsc{ii}] and [O\,\textsc{iii}] doublet ratios were fixed at their theoretical values. The fit gives $z = 0.19604 \pm 0.00004$ (Fig.~\ref{fig:g1lines}).

The emission lines trace ongoing star formation. We corrected the H$\alpha$ flux for internal extinction with the Balmer decrement, H$\alpha$/H$\beta = 2.9 \pm 0.4$, which corresponds to a color excess of the ionized gas in G1 of $E(B-V)_{\rm G1} = 0.01^{+0.13}_{-0.11}$~mag for an intrinsic ratio of 2.86 and a Calzetti attenuation curve \citep{Calzetti2000}. The resulting luminosity, corrected for slit losses, $L_{{\rm H}\alpha} = 5.4^{+2.6}_{-1.6} \times 10^{40}$~erg\,s$^{-1}$, gives a star-formation rate ${\rm SFR} = 0.29^{+0.14}_{-0.08}\,M_\odot\,{\rm yr}^{-1}$ \citep{KennicuttEvans2012}. The line ratios, $\log([{\rm N}\,\textsc{ii}]/{\rm H}\alpha) = -0.6$ and $\log([{\rm O}\,\textsc{iii}]/{\rm H}\beta) = -0.2$, give an oxygen abundance of $12 + \log({\rm O/H}) = 8.6 \pm 0.2$, i.e.\ $\approx 0.8\,Z_\odot$ \citep{PettiniPagel2004}.

The continuum shows stellar absorption lines at the same redshift: Ca\,\textsc{ii}~H and K and the Balmer series from H$\delta$ to H$\theta$ (Fig.~\ref{fig:g1lines}b). High-order Balmer absorption arises mainly in A-type stars and indicates stars formed within the last $\sim 1$~Gyr, and the weak 4000~\AA\ break ($D_n(4000) = 1.29 \pm 0.03$) corresponds to a light-weighted stellar age of $\sim 1$--$3$~Gyr \citep{Kauffmann2003}. Together with the emission lines, this indicates that G1 has been forming stars continuously for $\gtrsim 1$~Gyr.

\subsubsection{Gas kinematics}\label{sec:g1_kin}
\begin{figure*}
    \centering
    \includegraphics[width=1\linewidth]{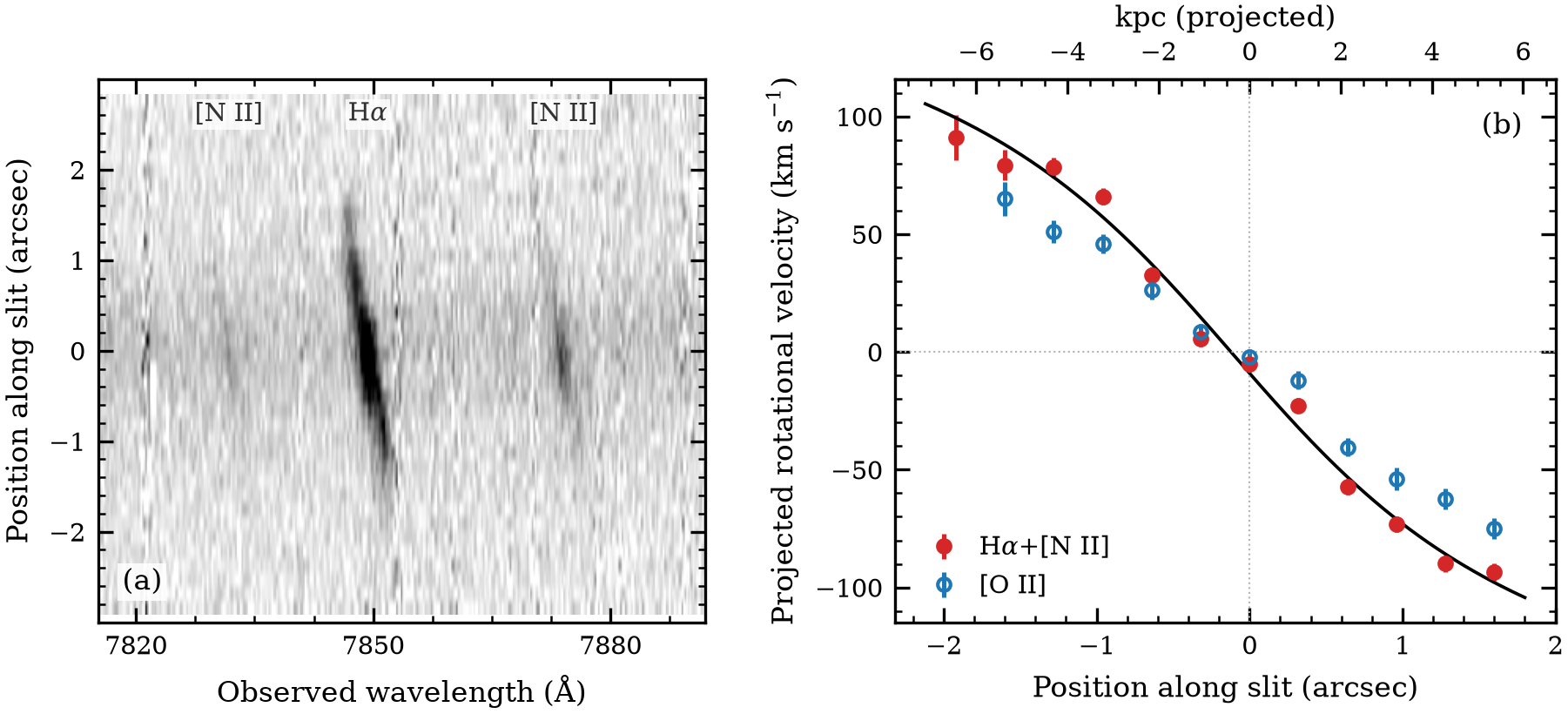}
    \caption{\textbf{Gas kinematics of G1.}
    \textbf{(a)} Two-dimensional X-shooter spectrum around H$\alpha$ and [N\,\textsc{ii}]; the tilt of the lines traces the rotation.
    \textbf{(b)} Projected rotational velocity (line-of-sight velocity relative to the systemic redshift) along the slit from H$\alpha$ + [N\,\textsc{ii}] (filled) and [O\,\textsc{ii}] (open),
    with an arctangent model fitted to the H$\alpha$ points.}
    \label{fig:g1kin}
\end{figure*}

The ionized gas shows a symmetric, monotonic velocity gradient along the slit (Fig.~\ref{fig:g1kin}), measured in $0.3''$ bins from H$\alpha$ + [N\,\textsc{ii}] and confirmed by [O\,\textsc{ii}]. The observed velocity amplitude of $95$~km\,s$^{-1}$ over $\pm 6$~kpc gives $v_{\rm rot} \gtrsim 115$~km\,s$^{-1}$ after correction for the $26^\circ$ angle between the slit and the major axis and for the inclination ($i \simeq 74^\circ$). With a central velocity dispersion of $\sigma \simeq 30$~km\,s$^{-1}$, $v/\sigma \approx 4$, G1 is a rotation-supported disk.

Although several large-offset short GRBs have been associated with early-type hosts \citep[e.g., GRBs~050509B, 070809 and 090515;][]{Bloom2006,Berger2010}, rotating disks have also been found in the hosts of the short GRBs~050709 \citep[$\sigma \approx 30$~km\,s$^{-1}$;][]{NicuesaGuelbenzu2021} and 100206A \citep[$\Delta v \approx 420$~km\,s$^{-1}$ across the disk;][]{Perley2012} and of the supernova-less GRB~060505 \citep[$v_{\rm rot} \approx 212$~km\,s$^{-1}$;][]{Thoene2008}. A binary with a kick of $\sim 100$~km\,s$^{-1}$, within the range inferred from short-GRB offsets \citep[$\sim 20$--$140$~km\,s$^{-1}$;][]{Fong2013} and below the escape velocity of G1, would remain bound and reach the observed 23.3-kpc offset in $\gtrsim 230$~Myr, consistent with the delay times expected for neutron star mergers. This offset lies in the upper tail of the short-GRB distribution \citep[median $4.5$~kpc;][]{Fong2013}, as does that of GRB~230307A, $\approx 40$~kpc from a low-mass spiral host \citep{Yang2024}.

\subsubsection{Stellar population}\label{sec:g1_sed}
We modeled the photometry of G1 (Table~\ref{tab:optical}) together with the X-shooter spectrum, both corrected for Galactic extinction, with Prospector \citep[v1.4;][]{Prospector} and FSPS \citep{Conroy2009,Conroy2010}, assuming a Kroupa initial mass function. The model has a delayed-$\tau$ star-formation history with free stellar mass, age and timescale $\tau$, Calzetti dust attenuation \citep{Calzetti2000} with a free color excess of the stellar light, $E(B-V)_{\rm G1}$, and nebular emission with a free ionization parameter. The stellar metallicity was fixed at the gas-phase value ($\log Z/Z_\odot = -0.1$; Sec.~\ref{sec:g1_spec}). Telluric bands were masked, and each X-shooter arm was scaled by a free constant to account for slit losses. The posterior was sampled with \texttt{dynesty} \citep{Speagle2020}.

The fit gives $\log(M_\star/M_\odot)=9.54\pm0.01$, a star-formation rate averaged over the past $100$~Myr of ${\rm SFR}=0.21\pm0.01\,M_\odot\,{\rm yr}^{-1}$, a mass-weighted age of $1.54\pm0.06$~Gyr and $E(B-V)_{\rm G1} \lesssim 0.01$ for the stellar light, consistent with the Balmer decrement. The age agrees with that indicated by the Balmer absorption and the 4000~\AA\ break (Sec.~\ref{sec:g1_spec}). The star-formation rate agrees with that derived from the H$\alpha$ luminosity (Sec.~\ref{sec:g1_spec}), and G1 is a low-mass, star-forming galaxy.

\subsection{Chance-coincidence probability}\label{sec:host_pcc}
Chance-coincidence probabilities were computed following \citet{Bloom2002}, using the galaxy-count prescription of \citet{Becerra2023} and an effective radius that includes
the half-light radius of each candidate galaxy.
For G1 we used the Legacy Survey DR11 $r$-band magnitude ($r = 20.24$~AB after
correction for Galactic extinction), and the half-light radius from our S\'ersic fit to the FORS2 image ($r_{1/2} = 1.07''$, offset $6.94''$), which gives $P_{\rm cc} = 0.03$. 
G1 is therefore the most probable host among the galaxies detected in the field. For any undetected galaxy  with $R > 26.8$ AB at the counterpart position 
the same estimator gives $P_{\rm cc} \gtrsim 2$\% \citep[see e.g., GRB\,061201 discussed in][]{Troja2026}. The alternative of an undetected host at the counterpart position is evaluated in Sec.~\ref{sec:odds}, together with the projected offset, the FORS2 non-detection and the afterglow redshift constraint.

\subsection{Limits on an underlying host galaxy}\label{sec:host_limits}

\begin{figure*}
    \centering
    \includegraphics[width=1\linewidth]{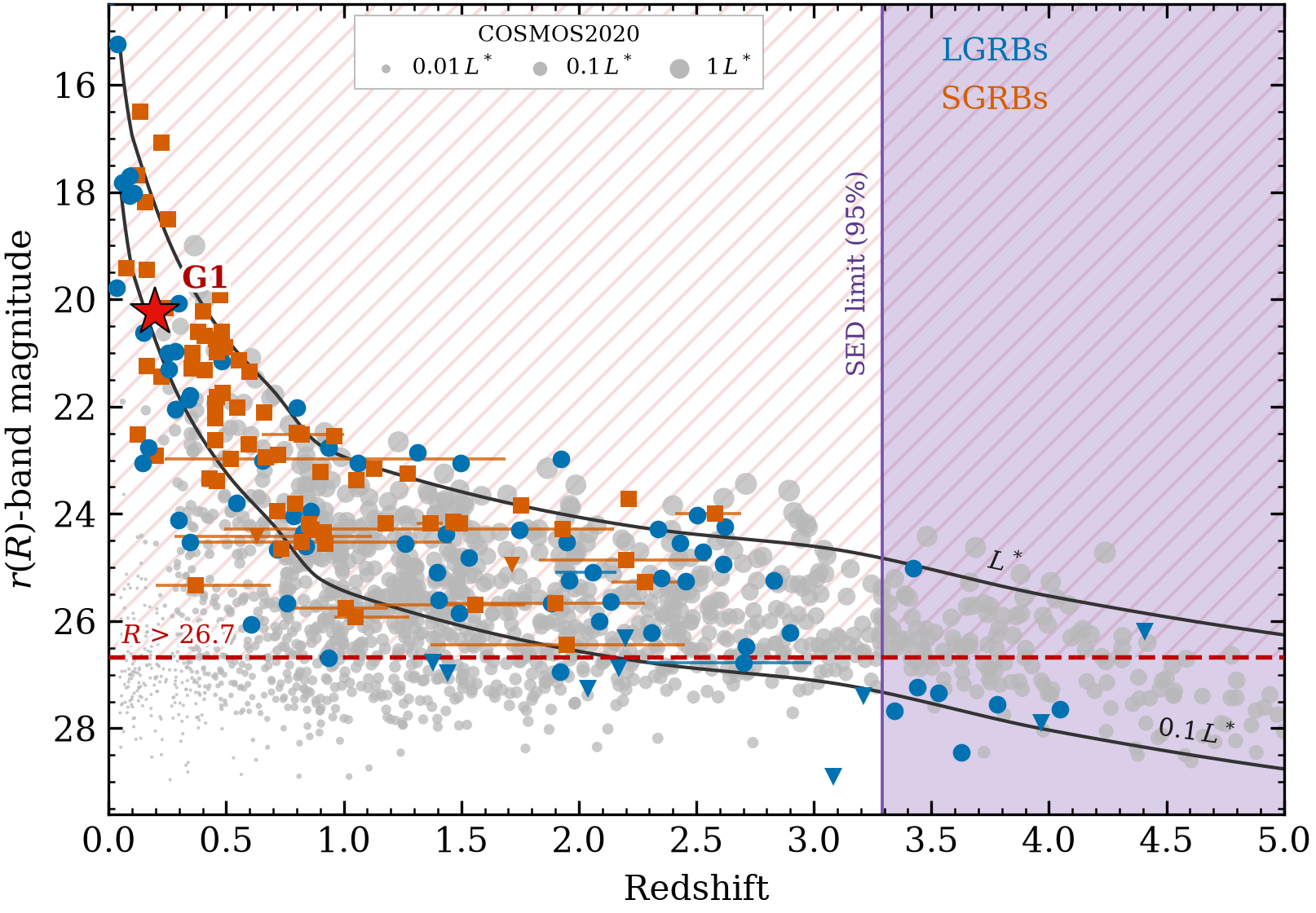}
    \caption{\textbf{Limit on a host galaxy at the position of EP251021b.}
    Apparent $r$- or $R$-band magnitude versus redshift for the hosts of long GRBs (blue circles;
    \citealt{Hjorth2012,Blanchard2016Offsets,Taggart2021}) and short GRBs (vermilion squares;
    \citealt{Fong2022Hosts,OConnor2022Offsets}), corrected for Galactic extinction; downward triangles are $3\sigma$ upper
    limits, and horizontal bars the 68\% ranges of photometric redshifts \citep{Schady2006,vanderHorst2015,Fong2022Hosts}. The red star marks G1. Gray circles are field galaxies from the COSMOS2020 catalog
    \citep{Weaver2022}, with symbol size increasing with luminosity relative to $L^\ast$, and the black curves the observed magnitudes of $L^\ast$ and $0.1\,L^\ast$ star-forming galaxies
    \citep{Blanton2003,Willmer2006,ReddySteidel2009,Finkelstein2015}. The red dashed line is the depth of the
    VLT/FORS2 image at the position of the counterpart, corrected for Galactic extinction ($R > 26.7$, $3\sigma$); a host in the hatched region would
    have been detected. The purple band marks $z > 3.3$, excluded at the 95\% confidence level by the afterglow spectral energy
    distribution (Sec.~\ref{sec:agsed}).}
    \label{fig:hostlimit}
\end{figure*}

No source is detected at the position of the counterpart in the FORS2 image, to $R > 26.7$~AB after correction for Galactic extinction. Fig.~\ref{fig:hostlimit} compares this limit with the $r$- or $R$-band magnitudes of the hosts of long GRBs \citep{Hjorth2012,Blanchard2016Offsets,Taggart2021} and short GRBs \citep{Fong2022Hosts,OConnor2022Offsets}, all corrected for Galactic extinction, and with field galaxies from the COSMOS2020 catalog \citep{Weaver2022}. The redshift of the burst is bounded independently by the afterglow: the detection in the VT$_B$ band implies $z < 3.3$ at the 95\% confidence level (Sec.~\ref{sec:agsed}).

An $L^*$ galaxy would have been detected anywhere in this range, and a $0.1\,L^*$ galaxy out to $z \simeq 2.2$. All 70 short-GRB hosts detected in $r$ or $R$ are brighter than our limit, as are 86\% of the long-GRB hosts (80\% in the optically unbiased TOUGH sample).

At $z=2$, the observed gamma-ray duration of $6.2$~s would correspond to a rest-frame duration of $2.1$~s, placing EP251021b at the short-duration end of the long-GRB population.

\subsection{Host-hypothesis odds}\label{sec:odds}

We compare two hypotheses for the origin of EP251021b: a compact-object merger in G1, displaced from the galaxy by a natal kick ($H_1$), and a long GRB in a separate host at the transient position that is too faint to be detected, with G1 lying nearby by chance ($H_2$). The data $D$ are the angular separation $\theta = 6.94''$ from G1, the FORS2 nondetection at the transient position ($R > 26.7$~mag; Sec.~\ref{sec:host_limits}) and the redshift constraint from the afterglow SED (Sec.~\ref{sec:agsed}).



Under $H_1$, we estimate the offset density $p_1(\theta)$ by smoothing the short-GRB distribution in log projected offset \citep{Fong2022Hosts} and converting it to an angular density at the redshift of G1. Under $H_2$, we use the Poisson nearest-neighbor density $p_2(\theta)=2\pi\theta\Sigma\exp(-\pi\theta^2\Sigma)$, where $\Sigma$ is the surface density of field galaxies at least as bright as G1, inferred from Sec.~\ref{sec:host_pcc}.

For each of the $N=125$ long-GRB hosts in the combined TOUGH and \textit{HST} samples \citep{Hjorth2012,Blanchard2016Offsets}, we estimate the probability $q_i$ that it is fainter than the FORS2 limit. Assuming a uniform redshift prior in the SED fit, we use the marginal redshift density from the chain as a relative likelihood $w(z)$, normalized to unity at its peak. We set $w_i=w(z_i)$ for hosts with measured redshifts, assign unit weight to the 17 hosts without measured redshifts, and assign zero weight to the seven at $z>5$. We assign unit probability to the FORS2 nondetection under $H_1$ and treat the chance alignment of G1 as independent of the true host under $H_2$. The Bayes factor is then
\begin{equation}
K=\frac{p(D\mid H_1)}{p(D\mid H_2)}=\frac{p_1(\theta)\,w(z_{\rm G1})}{p_2(\theta)\,N^{-1}\sum_{i=1}^{N}w_iq_i}.
\end{equation}

The SED-weighted nondetection fraction, $\sum_i w_iq_i/\sum_i w_i$, is $16.4$--$22.4\%$, and the Bayes factor is $K=33$--$45$ in favor of $H_1$. The endpoints reflect the treatment of shallow host magnitude limits. For equal prior odds, the posterior probability of $H_2$ is $P(H_2\mid D)=(1+K)^{-1}=2.2$--$3.0\%$. Within this two-hypothesis comparison, the data strongly favor a merger associated with G1 over a long GRB in an undetected host.


\end{document}